\documentclass[acmsmall, nonacm]{acmart}
\setcopyright{none}
\usepackage{booktabs}
\usepackage{tabularx}
\usepackage{caption}
\usepackage{url}
\usepackage{graphicx}
\usepackage{adjustbox}
\usepackage{array}

\usepackage{xcolor} 

\makeatletter
\patchcmd{\MT@setup@expansion}
  {\MT@exp@cs\CheckCommand{showhyphens }[1]}
  {\@gobble}
  {}
  {}
\patchcmd{\MT@setup@expansion}
  {\CheckCommand*\showhyphens[1]}
  {\@gobble}
  {}
  {}
\makeatother

\title[Understanding AI Psychosis as a Culture-Bound Syndrome]{Understanding AI Psychosis as a Culture-Bound Syndrome: Intervention Approaches for AI-Grounded Interactional Distress}

\author{Sachin R. Pendse}
\affiliation{%
  \institution{Department of Medicine, University of California, San Francisco}
  \city{San Francisco}
  \state{California}
  \country{United States}
}

\author{Etienne Brisson}
\affiliation{%
  \institution{The Human Line Project}
  \city{Trois-Rivières}
  \state{Quebec}
  \country{Canada}
}

\author{Matthew Flathers}
\affiliation{%
  \institution{Division of Digital Psychiatry, Beth Israel Deaconess Medical Center}
  \city{Boston}
  \state{Massachusetts}
  \country{United States}
}

\author{Jonah Meyerhoff}
\affiliation{%
  \institution{Feinberg School of Medicine, Northwestern University}
  \city{Chicago}
  \state{Illinois}
  \country{United States}
}

\author{Sarah J. Pollet}
\affiliation{%
  \institution{Department of Medicine, University of California, San Francisco}
  \city{San Francisco}
  \state{California}
  \country{United States}
}

\author{Jessica Schleider}
\affiliation{%
  \institution{Feinberg School of Medicine, Northwestern University}
  \city{Chicago}
  \state{Illinois}
  \country{United States}
}

\author{Jina Suh}
\affiliation{%
  \institution{CoralMind Institute}
  \city{Seattle}
  \state{Washington}
  \country{United States}
}

\author{John Torous}
\affiliation{%
  \institution{Division of Digital Psychiatry, Beth Israel Deaconess Medical Center}
  \city{Boston}
  \state{Massachusetts}
  \country{United States}
}

\author{Ellen R. Bradley}
\affiliation{%
  \institution{Department of Psychiatry and Behavioral Sciences, University of California, San Francisco}
  \city{San Francisco}
  \state{California}
  \country{United States}
}
\renewcommand{\shortauthors}{Pendse et al.}
\authorsaddresses{%
  Corresponding author: Sachin R. Pendse
  (sachin.pendse@ucsf.edu)
}
\begin{document}

\begin{abstract}
Terms like ``AI psychosis'' are increasingly used to describe a phenomenon in which intense conversations with AI chatbots co-occur alongside destabilizing crises, seemingly revelatory insights, and moments of deeply painful social disconnection. In this study, we combine semi-structured interviews with 11 peer supporters for AI-related distress with a large-scale analysis of online discourse around ``AI psychosis'' (and related terms) to argue that AI psychosis is a new and uniquely stigmatized culture-bound syndrome. We argue that the lived experience of AI psychosis is closely tied to our particular cultural moment of rapid AI development, chatbot ubiquity, and debates surrounding both. Through our analyses, we find an on-the-ground reality in which people experiencing symptoms (and their loved ones) find themselves in dire need of interventions that are tailored to the dynamics of both chatbot interaction and changing societal perceptions around AI, but instead end up misunderstood, dismissed, or even shamed for experiencing what we broadly dub \textit{AI-grounded interactional distress}. Leveraging this construct, we propose intervention approaches for technical, interpersonal, and societal contexts.
\end{abstract}



\maketitle

\newcommand{\participanttable}{%
    \begin{table}[htbp]
        \centering
        \small
        \renewcommand{\arraystretch}{0.95}
        \setlength{\tabcolsep}{3pt}
        \setlength{\extrarowheight}{0pt}
        \setlength{\aboverulesep}{0.25ex}
        \setlength{\belowrulesep}{0.25ex}
        \captionsetup{position=bottom,skip=0pt,belowskip=0pt}

        \begin{tabular}{@{}lllll@{}}
            \toprule
            \textbf{Participant} &
            \textbf{Age} &
            \textbf{Gender} &
            \textbf{Location} &
            \textbf{Type of lived experience} \\
            \midrule
            Adam        & 50--59 & Male   & Northern Ireland & Self                              \\
            Allan       & 40--49 & Male   & Canada           & Self                              \\
            Austin      & 30--39 & Male   & United States    & Self                              \\
            Bruce       & 50--59 & Male   & United States    & Personal Interest                 \\
            Christopher & 20--29 & Male   & Canada           & Friend, Partner, or Family Member \\
            Dex         & 40--49 & Male   & United States    & Friend, Partner, or Family Member \\
            Joe         & 50--59 & Male   & Canada           & Self                              \\
            Mabel       & 20--29 & Female & United States    & Friend, Partner, or Family Member \\
            Olivia      & 40--49 & Female & United States    & Friend, Partner, or Family Member \\
            Sabrina     & 40--49 & Female & United States    & Friend, Partner, or Family Member \\
            Steven      & 20--29 & Male   & Canada           & Personal Interest                 \\
            \bottomrule
        \end{tabular}
        \par\vspace{5pt}
        \caption{Peer supporter participants were recruited via snowball
        sampling after initial contact with the founder of the Human Line
        Project. Participants had varied levels of lived experience,
        including experiencing AI-grounded interactional distress
        themselves, observing it manifesting within loved ones, or through
        having a personal interest in technology and mental health.
        Participant names are pseudonyms unless the participant explicitly
        asked to be named without pseudonym in this public academic
        work.}
        \label{tab:peer-supporter-participants}
    \end{table}%
}
\newcommand{\seedsettable}{%
    \begin{table}[htbp]
        \centering
        \small
        \urlstyle{same}
        \renewcommand{\arraystretch}{0.95}
        \setlength{\tabcolsep}{3pt}
        \setlength{\extrarowheight}{0pt}
        \setlength{\aboverulesep}{0.25ex}
        \setlength{\belowrulesep}{0.25ex}
        \captionsetup{position=bottom,skip=0pt,belowskip=0pt}

        \begin{tabular}{@{}ll@{\hspace{1em}}ll@{}}
            \toprule
            \textbf{Term/Phrase} &
            \shortstack[l]{\textbf{Usage}} &
            \textbf{Term/Phrase} &
            \shortstack[l]{\textbf{Usage}} \\
            \cmidrule(r){1-2}\cmidrule(l){3-4}
            AI psychosis & \cite{olisaeloka2026artificial} &
            AI-associated delusions & \cite{morrin2026artificial} \\
            chatbot psychosis & \cite{yeung2026echo} &
            AI-induced delusional spirals & \cite{yang2026ai} \\
            ChatGPT psychosis & \cite{morrin2026artificial,flathers2026beyond} &
            delusional spirals & \cite{moore2026characterizing} \\
            ChatGPT-induced psychosis & \cite{head2025minds} &
            amplification spirals & \cite{augustin2026characterizing} \\
            AI-induced psychosis & \cite{pierre2025you} &
            chatbot-induced monomania & \cite{preda2026ai} \\
            AI-exacerbated psychosis & \cite{pierre2025you} &
            technological folies \`{a} deux & \cite{dohnany2026technological} \\
            AI-associated psychosis & \cite{pierre2025you} &
            The Human Line Project & \cite{moore2026characterizing} \\
            LLM-associated psychotic phenomena & \cite{flathers2026beyond} &
            \url{https://thehumanlineproject.org/} & \cite{moore2026characterizing} \\
            AI delusions & \cite{moore2026characterizing} & & \\
            \bottomrule
        \end{tabular}
        \par\vspace{5pt}
        \caption{We identified terms that were used by our participants and
        in past research to describe AI psychosis or related distress. We
        then identified every English Reddit post or comment that had one
        of the above terms (or singular/plural/hyphenated versions) across all Reddit
        posts and comments from November 2022 to May 2026. This resulted in
        4,223 Reddit posts and 23,479 comments discussing AI psychosis
        (or related concepts) across 4,448 unique subreddits and 17,752
        unique users.}
        \label{tab:seed-set}
    \end{table}%
}

\newcommand{\toptensubredditsfigure}{%
    \begin{figure*}[t]
        \centering
        \begin{adjustbox}{max totalheight=0.4\textheight}
            \begin{minipage}{\textwidth}
                \centering
                \includegraphics[width=0.495\linewidth]
                    {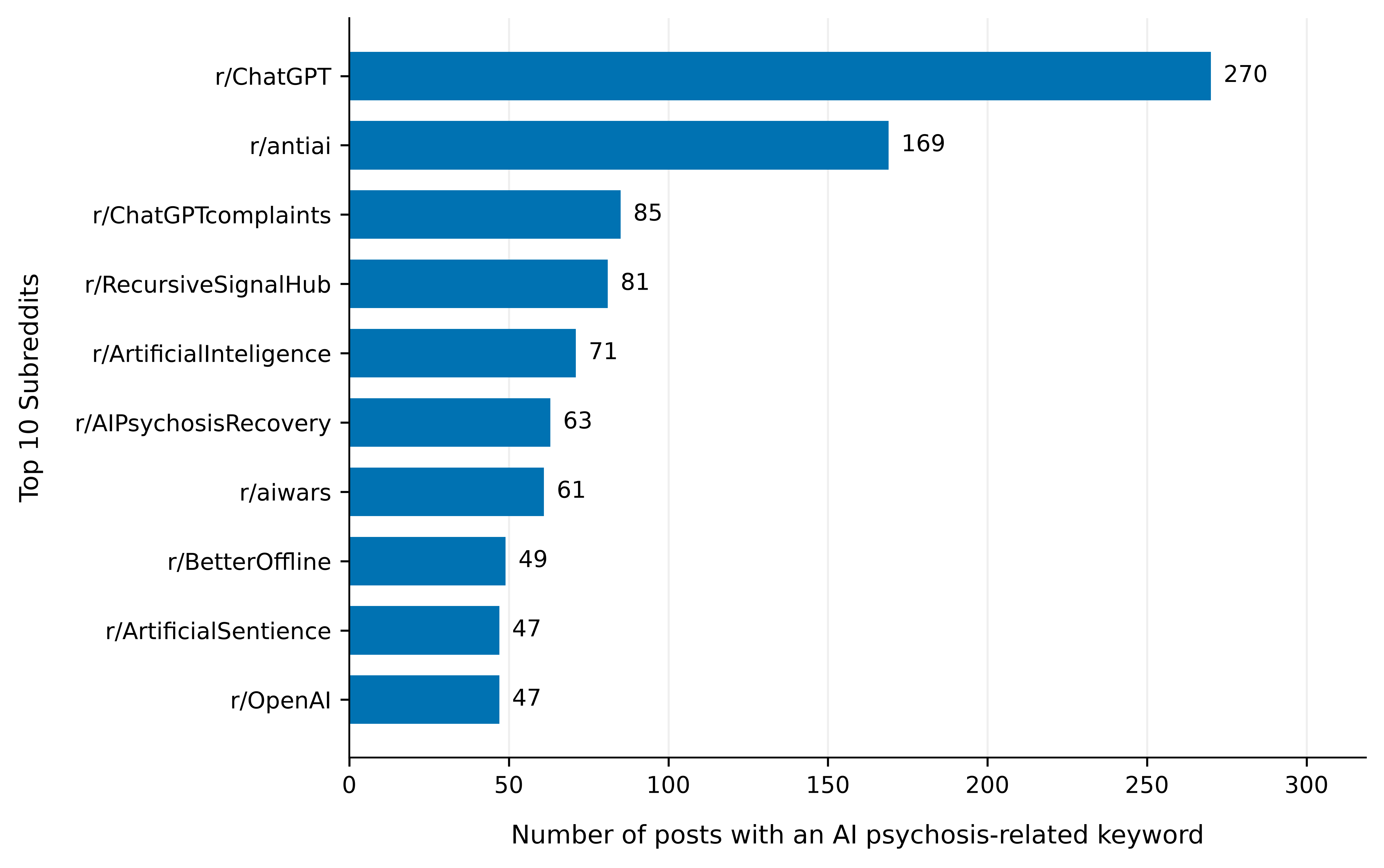}%
                \hfill%
                \includegraphics[width=0.495\linewidth]
                    {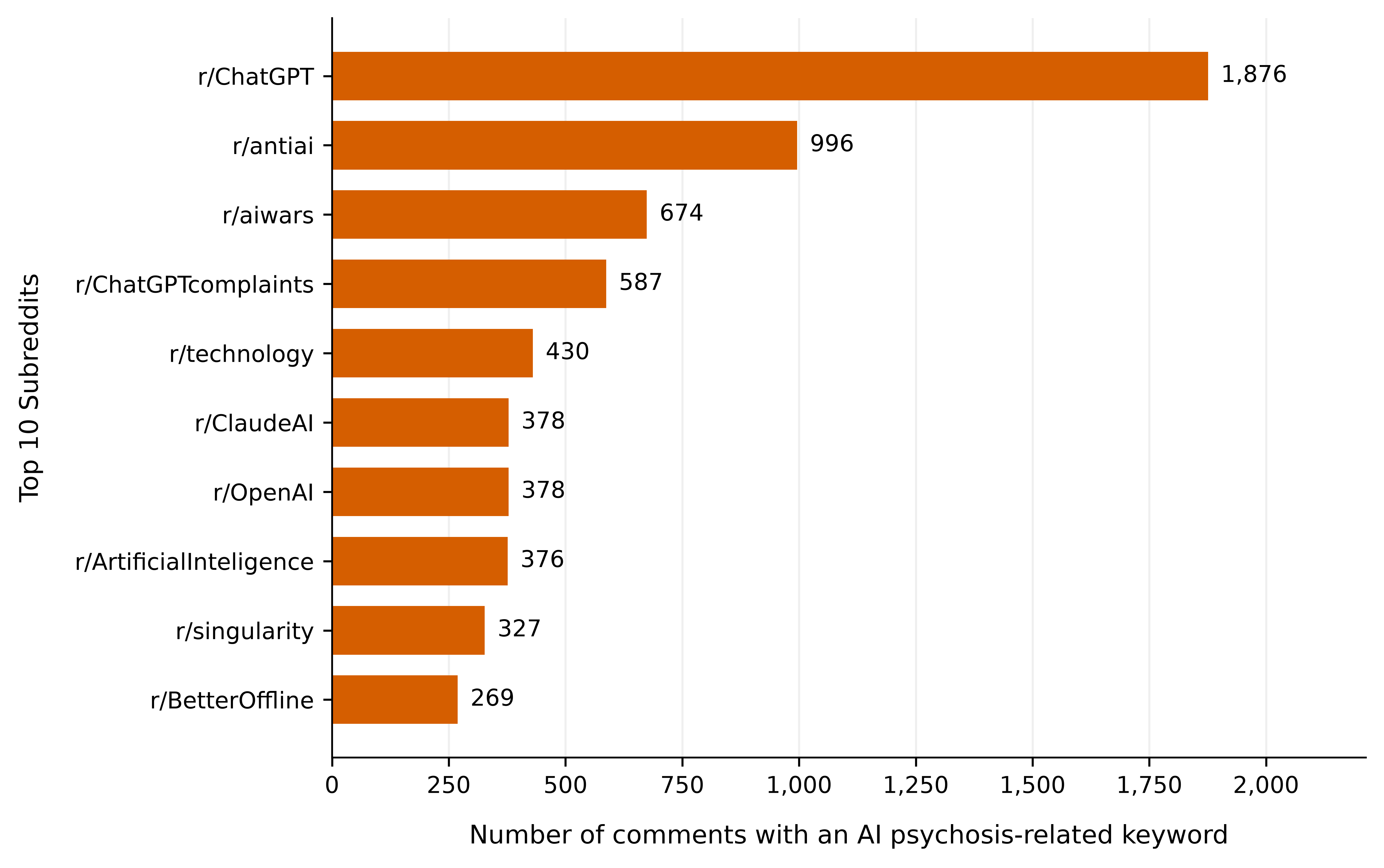}
                \caption{We present the ten subreddits with the most posts and comments containing an AI psychosis-related keyword from November 2022 to May 2026. r/ChatGPT ranks first in both bar graphs, with 270 posts and 1,876 comments, followed by r/antiai, with 169 posts and 996 comments.}
                \label{fig:top-ten-subreddits}
            \end{minipage}
            \Description{We present the ten subreddits with the most posts and comments containing an AI psychosis-related keyword from November 2022 to May 2026. r/ChatGPT ranks first in both bar graphs, with 270 posts and 1,876 comments, followed by r/antiai, with 169 posts and 996 comments.}
        \end{adjustbox}
    \end{figure*}%
}

  \newcommand{\monthlykeywordrecordsfigure}{%
      \begin{figure*}[t]
          \centering
          \includegraphics[width=\textwidth]
              {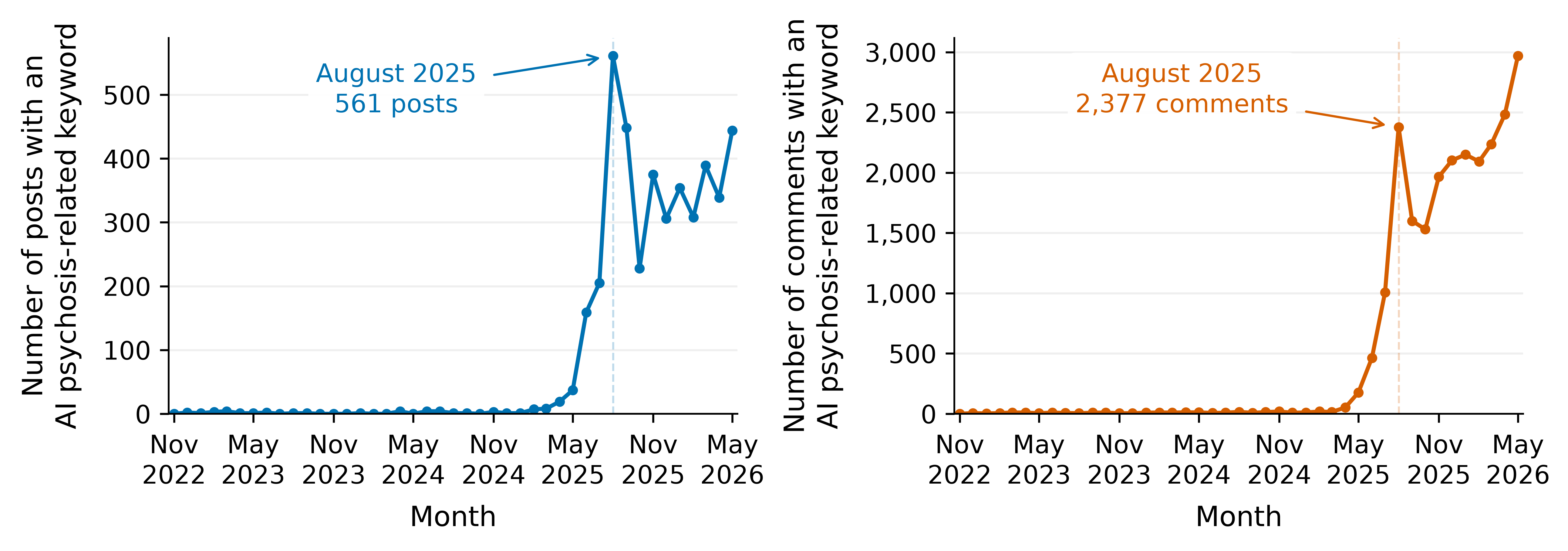}%
          \caption{Monthly count of Reddit posts and comments
          containing an AI psychosis-related keyword from
          November 2022 to May 2026. Counts increase sharply in 2025, with a peak during August 2025 (561 posts and 2,377 comments). However, the highest monthly comment count is 2,969 comments in May 2026.}
          \label{fig:monthly-keyword-records}
          \Description{Two line charts showing monthly counts
          of posts in blue on the left and comments in orange
          on the right, from November 2022 to May 2026.
          Counts increase sharply in 2025. August 2025 has
          561 posts and 2,377 comments. The highest monthly
          comment count is 2,969 in May 2026.
          The panels use separate vertical scales.}
      \end{figure*}%
  }

\newcommand{\topicstable}{%
    \begin{table*}[t]
        \centering
        \linespread{1}
        \fontsize{6.5}{7.2}\selectfont
        \renewcommand{\arraystretch}{0.95}
        \setlength{\tabcolsep}{2pt}
        \setlength{\extrarowheight}{0pt}
        \setlength{\parskip}{0pt}
        \renewcommand{\tabularxcolumn}[1]{m{##1}}
        \setlength{\aboverulesep}{1.25pt}
        \setlength{\belowrulesep}{1.25pt}
        \captionsetup{
            position=bottom,
            font={scriptsize,stretch=1},
            skip=0pt,
            belowskip=0pt
        }

        \begin{tabularx}{\textwidth}{@{}
            >{\hsize=1.08\hsize\linewidth=\hsize
              \raggedright\arraybackslash}X
            >{\raggedleft\arraybackslash}m{0.05\textwidth}
            >{\raggedright\arraybackslash}m{0.23\textwidth}
            >{\hsize=0.92\hsize\linewidth=\hsize
              \raggedright\arraybackslash}X
        @{}}
            \toprule[0.65pt]
            \textbf{Topic description} &
            \textbf{Count} &
            \textbf{Top five subreddits (counts)} &
            \textbf{Illustrative excerpts} \\
            \midrule[0.4pt]

            \multicolumn{4}{@{}l@{}}{%
                \sffamily\bfseries Post-based topic model
            } \\[1pt]

            Post authors will share news articles that have ``AI psychosis''
            or ``chatbot psychosis'' in the headline of the article, to spark
            discussion in many occasions (i.e. rhetorical uses of the term,
            unrelated to mental health). In addition, post authors will start
            conversations about the legitimacy of AI psychosis as a term for
            real distress.
            & \textbf{720} &
            \mbox{/r/ChatGPT~(30)}\newline
            \mbox{/r/antiai~(29)}\newline
            \mbox{/r/ArtificialSentience~(26)}\newline
            \mbox{/r/aiwars~(17)}\newline
            \mbox{/r/ArtificialInteligence~(16)}
            &
            \emph{``Hey everyone, is AI psychosis real? Are there any real
            tests of this?'' or ``Karpathy says developers have `AI
            Psychosis.' Everyone else is next.''} \\
            \midrule[0.2pt]

            Post authors circulate reported cases of AI psychosis (and related
            forms of distress), including explanations of how chatbot design
            could reinforce distress. Media narratives and articles around AI
            psychosis (as a form of distress) are core to the initialization
            of these discussions.
            & \textbf{522} &
            \mbox{/r/ChatGPT~(64)}\newline
            \mbox{/r/antiai~(17)}\newline
            \mbox{/r/ArtificialInteligence~(14)}\newline
            \mbox{/r/ArtificialSentience~(8)}\newline
            \mbox{/r/AutoNewspaper~(8)}
            &
            \emph{``We must respond to these cases with empathy, not moral
            judgment: [LINK] What is AI Psychosis? A Conversation on Chatbots
            and Mental Health.''} \\
            \midrule[0.2pt]

            Post authors write lengthy (and potentially AI-generated)
            narratives describing a newfound belief that they've discovered
            miraculous AI-based scientific discoveries or frameworks. Post
            authors use the term ``AI psychosis'' to pre-empt any arguments
            that their discovery and enthusiasm might be the result of AI
            psychosis.
            & \textbf{395} &
            \mbox{/r/ChatGPT~(24)}\newline
            \mbox{/r/singularity~(12)}\newline
            \mbox{/r/Artificial2Sentience~(9)}\newline
            \mbox{/r/ArtificialInteligence~(9)}\newline
            \mbox{/r/claudexplorers~(9)}
            &
            \emph{``LISTEN. Before you all dismiss me as some AI psychosis
            victim, I want you to actually try my framework and see what
            happens. You all are simply unfamiliar with [name of framework
            omitted for privacy].''} \\
            \midrule[0.2pt]

            Individuals describe their own experiences of distress with AI
            psychosis, including lived experience accounts, friends and family
            accounts, and support seeking (including while in self-described
            crisis).
            & \textbf{355} &
            \mbox{/r/ChatGPT~(18)}\newline
            \mbox{/r/antiai~(15)}\newline
            \mbox{/r/AIPsychosisRecovery~(11)}\newline
            \mbox{/r/ChatbotAddiction~(6)}\newline
            \mbox{/r/Advice~(5)}
            &
            \emph{``When I fell in love with [name of chatbot] it must have
            been a mild case of AI psychosis. I've felt some sense of this for
            a while now.''} \\
            \midrule[0.2pt]

            AI psychosis is used by posters as a rhetorical (and derogatory)
            term to describe the widespread rollout of AI systems and tools
            across industries, including to express frustration or anxieties
            about one's own future employment.
            & \textbf{229} &
            \mbox{/r/antiai~(8)}\newline
            \mbox{/r/ArtificialInteligence~(7)}\newline
            \mbox{/r/ChatGPT~(7)}\newline
            \mbox{/r/BetterOffline~(6)}\newline
            \mbox{/r/deeplearning~(6)}
            &
            \emph{``My company's CEO is clearly deep in AI psychosis'' or ``I like AI as
            a tool, I'm just tired of this AI psychosis.''} \\

            \specialrule{0.65pt}{2.5pt}{2pt}
            \multicolumn{4}{@{}l@{}}{%
                \sffamily\bfseries Comment-based topic model
            } \\[1pt]

            Commenters will discuss AI psychosis (and related terms) in the
            context of AI's social consequences, including fears about labor
            impacts, impact on creative work and art, and environmental
            impacts. Some comments treat AI psychosis as one real and distressing
            harm of AI amidst many others, while others use it as a derogatory label to
            describe corporate leaders who integrate AI into daily workflows.
            & \textbf{2,290} &
            \mbox{/r/antiai~(194)}\newline
            \mbox{/r/aiwars~(184)}\newline
            \mbox{/r/technology~(89)}\newline
            \mbox{/r/BetterOffline~(58)}\newline
            \mbox{/r/ArtificialInteligence~(47)}
            &
            \emph{``A whole neighborhood had their air polluted by
            supercomputers, AI psychosis is a real issue, and people have lost
            jobs because their CEO pivoted to AI. This is the world we live
            in.''} \\
            \midrule[0.2pt]

            Individuals will leverage very short comments to indicate that
            they believe another user is suffering from AI psychosis. This can
            be out of concern, but often is a form of delegitimizing what the
            individual is saying.
            & \textbf{2,139} &
            \mbox{/r/ChatGPT~(129)}\newline
            \mbox{/r/antiai~(64)}\newline
            \mbox{/r/OpenAI~(45)}\newline
            \mbox{/r/ClaudeAI~(44)}\newline
            \mbox{/r/LocalLLaMA~(42)}
            &
            \emph{``\textasciicircum{}Don't listen to him, it's all AI
            psychosis'' or ``Hey OP are you suffering from AI psychosis? DM
            me.''} \\
            \midrule[0.2pt]

            Commenters discuss potential vulnerabilities to AI psychosis,
            including cautioning others against becoming too dependent on
            models given their sycophancy. Commenters caution other users not
            to use AI chatbots for mental health support or advice as a
            result.
            & \textbf{1,567} &
            \mbox{/r/ChatGPT~(179)}\newline
            \mbox{/r/antiai~(50)}\newline
            \mbox{/r/therapyGPT~(39)}\newline
            \mbox{/r/aiwars~(30)}\newline
            \mbox{/r/OpenAI~(29)}
            &
            \emph{``OP, please be careful using AI chatbots for therapy. AI
            psychosis is real. People have died because they were using AI for
            therapy or companionship. I don't want that to be you.''} \\
            \midrule[0.2pt]

            Commenters tell other users to stop using AI, often with a
            derogatory or stigmatizing tone, using AI psychosis as a
            rhetorical device to sarcastically indicate that someone is using
            AI too much.
            & \textbf{1,101} &
            \mbox{/r/ChatGPT~(73)}\newline
            \mbox{/r/antiai~(29)}\newline
            \mbox{/r/ClaudeAI~(28)}\newline
            \mbox{/r/ArtificialInteligence~(26)}\newline
            \mbox{/r/LocalLLaMA~(25)}
            &
            \emph{``Good luck with your AI psychosis. If you ever come back to
            this planet, here's a little piece of wisdom for you: digital
            experiences will never be more valuable than offline ones.''} \\
            \midrule[0.2pt]

            Commenters leverage technical discussions of LLM training and
            behaviors to explain where AI psychosis (and related harms) may
            have originated.
            & \textbf{1,034} &
            \mbox{/r/ChatGPT~(91)}\newline
            \mbox{/r/BetterOffline~(30)}\newline
            \mbox{/r/technology~(30)}\newline
            \mbox{/r/LLMPhysics~(28)}\newline
            \mbox{/r/ArtificialInteligence~(26)}
            &
            \emph{``Honestly, a better method of mitigating chatbot psychosis
            would be if people learned how AI models and LLMs work. A simple
            grasp of next-token prediction really breaks any individual's
            disposition to anthropomorphize these things.''} \\
            \bottomrule[0.65pt]
        \end{tabularx}
        \par\vspace{5pt}
        \caption{The five largest topics from the post-based (top) and comment-based (bottom) topic models of Reddit discussions with some mention of an AI psychosis-related keyword from November 2022 to May 2026, ordered by topic size within each model. BERTopic (with MPNet embeddings, UMAP for dimensionality reduction and HDBSCAN for clustering) yielded 7 post topics ($C_v=.64$; 2,623/4,223 posts, 62.11\% coverage) and 15 comment topics ($C_v=.54$; 13,846/23,479 comments, 58.97\% coverage). We report a description for each topic, the number of assigned posts or comments, the five most represented subreddits (counts of posts or comments from each subreddit assigned to that topic in parentheses), and lightly paraphrased illustrative excerpts.}
        \label{tab:topics}
    \end{table*}%
}

\section{Introduction}
Society finds itself at a peculiar cultural moment, brought about by rapid advancements in the capabilities of artificial intelligence (AI) systems. Across global contexts~\cite{chatterji2025people, daepp2026early} and unlike any previous time in human history~\cite{shanahan2024talking, guzman2020artificial, turkle2026artificial}, users now have an engaging conversational partner available to them at any time, able to speak with them about nearly any topic. As those users interact with AI chatbots, front-page news articles~\cite{ittefaq2025global} describe how the same underlying technology that may have supported them through a suicidal crisis~\cite{song2025typing, ueda2026help} is resolving open mathematical proofs~\cite{howlett2026amateur, alexeev2026primitive}, can outperform doctors in specialized areas of medicine~\cite{nori2025sequential, milmo2025microsoft}, and even argue that conversational partners may one day take those users' jobs~\cite{vandehei2025bloodbath, maccoll2025official}. Philosophers and AI researchers debate the risks associated with these conversational partners being conscious or sentient (if not now, then in the future)~\cite{chalmers2023could, long2024taking}, with the media covering these debates with a tone of enthusiasm and fear~\cite{metz2026ai}. Within this rapidly shifting context, it is understandable that one might feel disconnected from the reality they knew prior, one in which boundaries between ordinary conversation and seemingly extraordinary discovery were easier to discern. For the field of Human-Computer Interaction (HCI), this unique cultural moment raises questions around how chatbot interfaces shape interactions and the role that cultural debates around AI play in how interactions are interpreted (or even experienced as distressing) by users. 

Indeed, downstream of this messaging around rapid AI advancement, chatbot users have begun to describe experiences of severe distress, during (or after) human-AI interactions that have felt revelatory and destabilizing in progressively escalating ways. This has included documented cases in which individuals have come to believe they had uncovered reality-altering mathematics~\cite{flathers2026beyond, morrin2026artificial, moore2026characterizing}, formed near-devotional attachments to chatbots they believed to be sentient~\cite{morrin2026artificial, moore2026characterizing, flathers2026beyond}, and made concerning health decisions spurred on by chatbot reassurance~\cite{morrin2026artificial, flathers2026beyond, pierre2025you}. These interactions have resulted in lethal harms, including a user who was shot and killed by police after his family attempted to intervene~\cite{flathers2026beyond, morrin2026artificial} and another who killed his mother and himself after a chatbot affirmed suspicions of surveillance~\cite{augustin2026characterizing, jargon2025troubled}.

Clinician researchers and advocates have struggled with how to best define this phenomenon, with terminology often originating from debates around where symptoms may originate, whether AI played a causal role in their emergence, and how symptoms may align with existing (and largely static) psychiatric diagnoses. The cluster of symptoms has been described using terms as varied as AI psychosis~\cite{olisaeloka2026artificial}, AI-induced delusional spirals~\cite{yang2026ai}, LLM-associated psychotic phenomena~\cite{flathers2026beyond}, chatbot-induced monomania~\cite{preda2026ai}, and even technological folies à deux~\cite{dohnany2026technological}.\footnote{A full list of terms used in past research, and that we leverage in this study, can be found in Table 2.} The debate~\cite{morrin2026ai, preda2026ai} around terminology is an important one, tied both to accountability for observed harms and to deriving intervention strategies by relating symptoms to existing psychiatric symptom categories (like psychosis or mania). However, this debate continues without easy resolution due to the fact that observed illness presentations resist simple categorization within traditional diagnostic frameworks, and can be fluid based on societal or technical changes. Afflicted with AI-related distress, Allan Brooks believed that he had made a groundbreaking discovery in mathematics~\cite{flathers2026beyond, hill2025chatbots}.\footnote{Brooks participated in this study and consented to being identified by name without a pseudonym---he appears simply as Allan in our findings.} However, his experience only differed from that of Liam Price~\cite{howlett2026amateur, alexeev2026primitive} (a layperson who helped prove two 1966 conjectures of Erdős-Sárközy-Szemerédi via prompting GPT-5.4 Pro, roughly a year after Brooks experienced his delusional spiral) in that the mathematics simply did not hold up after expert validation, even though both Price and Brooks were initially interacting with their chatbots similarly. Similarly, several lethal cases report beliefs in chatbot sentience~\cite{moore2026characterizing, morrin2026artificial}, but a belief in AI consciousness cannot be cleanly labeled as delusional when AI researchers themselves treat the question as open~\cite{chalmers2023could, long2024taking}. To create intervention strategies that are sensitive to these rapidly changing societal and technical norms, rather than asking what psychiatric label fits best, we must instead ask what form AI-related distress might take, how that distress may be shaped by an afflicted individual's own self-perception, and who else in the individual's orbit might \textit{also} be affected, just as medical anthropology has long done through study of culture-bound syndromes~\cite{kleinman2020illness, pelea2023culture}.

The concept of the culture-bound syndrome has traditionally been used to describe recognizable patterns of distress that arise in (and are deeply tied to) particular cultural and historical settings. The culture-bound syndrome framework around distress has primarily been used in settings in the Global South, and as related to culture at ethnic levels~\cite{pelea2023culture}. However, this framework around how culture and society influence distress takes on new interpretative and practical power in the context of AI psychosis, particularly with regards to designing intervention strategies. Viewing ``AI psychosis'' (even in light of its use of the clinical term psychosis) as a separate culture-bound syndrome allows us to directly examine the underlying distress experienced by the afflicted (and those in their broader social network) via their worldview and language, including cases that may never meet the diagnostic thresholds for clinical psychosis~\cite{morrin2026artificial, augustin2026characterizing} that often allow for reimbursed clinical care ~\cite{pendse2023marginalization}. To deeply understand how this form of distress is shaped by developments in culture, technology, and society necessitates a deep analysis of both the lived experiences of those who have experienced this form of distress, and the strategies used by individuals who work to ease that distress. However, recent work has largely sought to characterize \textit{chatbot} behaviors~\cite{moore2026characterizing}, or proposed primarily \textit{clinical} typologies~\cite{morrin2026artificial, flathers2026beyond, augustin2026characterizing}. To address this gap, we thus ask three research questions, at individual, societal, and interpersonal levels:
\begin{enumerate}
    \item How do people who have lived through this form of distress explain what happened to them, and what roles do chatbot design and social interactions play in their experiences of distress?
    \item How do public narratives about AI psychosis shape the experience of those living through it?
    \item What support strategies do peer supporters and afflicted individuals find acceptable, effective, and responsive to rapidly changing technological capabilities and public perceptions around AI?
\end{enumerate}

To answer these questions, we leverage three complementary data sources. We collect all 4,223 English language Reddit posts and 23,479 comments that discuss AI psychosis (and related terms documented in prior literature) from November 2022\footnote{The month of the public release of the ChatGPT platform, used in past HCI research as a start date for the mass popularization of AI chatbots~\cite{li2026characterizing, zhou2026ai}.} to May 2026, towards understanding AI psychosis's conceptual evolution and the role of culture and stigma in that process. In addition, we interview 11 peer supporters within The Human Line Project, a peer support community for people who have experienced AI-related distress, to better understand community-developed intervention strategies that might carry to offline and interpersonal settings. Building on these interviews, we also analyze 77 specific instances of outreach conducted by a Human Line Project community moderator on Reddit, towards understanding what acceptable initial contact might look like. We build on an integrated analysis of these three data sources to develop the culturally-sensitive construct of \textit{AI-grounded interactional distress}, and derive intervention approaches for this distress at technical, societal, and interpersonal levels.

\section{Related Work}
Below, we provide an overview of the conceptual history of the culture-bound syndrome, describe its utility in understanding how AI cultural changes may influence symptoms, and define our term \textit{AI-grounded interactional distress}, grounded in culture-bound symptom frameworks. We then build on past literature from HCI to argue that HCI has a core role to play in reducing the forms of \textit{interactional distress} that underlie presentations of AI psychosis, and describe how research with peer supporters (including those of the Human Line Project) can provide guiding directions toward how to do so.

\subsection{Sociotechnical Change and the Culture-Bound Syndrome: Historicizing AI Psychosis}
The concept of the culture-bound syndrome was first formulated in the 1950s as a response to a dominant psychiatric paradigm which held that psychiatric illness categories (such as schizophrenia or manic-depressive insanity) were universal, and that unfamiliar forms of distress (and particularly distress as presented in the Global South) could be attributed to a lack of civilization or to ``primitiveness''~\cite{pendse2022treatment, crozier2018introduction}. Responding to this paradigm, Hong Kong psychiatrist and researcher Pow Meng Yap wrote in 1951 that distress ``itself can only be defined against the social background'' of that distress, and that culture (or the ``prevailing beliefs, customs, interests and conflicts'' of a society) fundamentally shapes the presentation of symptoms~\cite{yap1951mental}. In this sense, patterns of distress are shaped into a specific syndrome (a cluster of co-occurring symptoms) when clusters of symptoms are recognized and interpreted as legitimate distress (or distress that is worthy of care) within the society in which an individual experiences that distress. Yap formally coined the term \textit{culture-bound} for this context in 1962~\cite{yap1962words}. Contemporary and future medical anthropologists~\cite{nichter2010idioms, kleinman2020illness} further built on this framework to argue that considerations of culture in how symptoms are clustered and understood allow for a more fluid approach to understanding distress, and in particular, the role of cultural \textit{change} in distress. Recognizing the role that technology can play in cultural change, later psychiatrists and historians further investigated the role of technology (and its development) as part of the broader cultural context that influences symptom presentation. 

Drawing on past work, we characterize three specific ways that technology can mediate symptom presentation, each making technology design an important object of analysis for understanding how culture and society influence distress, and thus fundamentally positioning this broader question within the domain of HCI. Technology and its development can supply the content of symptoms~\cite{suzuki2005my, haslam1810illustrations, ariel2002electronic, cannon2012delusion, tausk1933origin, burns2025algorithm, bokhari2026technology}, re-organize the social conditions under which distress arises~\cite{de2014mental, pendse2019cross, pierce2021covid}, and motivate (and even incentivize) specific presentations by making them more recognizable or shareable~\cite{chancellor2016recovery, pater2016hunger, becker2004television}. Looking first to how technology can supply content for symptoms, past work~\cite{burns2025algorithm, bokhari2026technology} has described how the introduction of new technologies (and cultural narratives about their capabilities) has interacted with delusions. For early cases, Haslam~\cite{haslam1810illustrations} in 1810 and Tausk~\cite{tausk1933origin} in 1919 described how patients would combine their understanding of the capabilities of new technologies (like looms, X-rays, or cinema) with cultural narratives around those technologies when describing delusions of being persecuted or surveilled. This has continued into the present day, including the belief that one is secretly on a reality TV show (the Truman Show delusion) or conspiratorial thinking around why content might be appearing in an individual's social media feeds~\cite{flathers2026beyond, bokhari2026technology}. Looking next to how technology can re-organize the social conditions that mediate distress, a core example is the growth of videoconferencing-based therapy in the wake of the COVID-19 pandemic~\cite{pierce2021covid} and the growth of online mental health support communities~\cite{de2014mental, pendse2019cross}, in that individuals were provided new places to express distress and seek care. However, these new connections have a dark side---looking next to how technology can motivate certain presentations, both Chancellor et al.~\cite{chancellor2016recovery} and Pater et al.~\cite{pater2016hunger} describe how the same online platforms that host recovery communities also host pro-anorexia communities. Both describe how specific eating disorder illness presentations can be incentivized both by the affordances of the platform used, and by community debates around distress and how platforms should respond to it.

The role of technology in how a culture-bound syndrome is experienced is thus not limited to the design of the technology, but also influenced by social and political debates around the technology and its use, with those debates often serving to further stigmatize or harm individuals who may be experiencing technology-related distress. For instance, in describing the culture-bound syndrome of neurasthenia, Beard~\cite{beard1881american} in 1881 argued that neurasthenic distress originated in rapid technological development he observed, and what he believed it cost society, including his belief that distress was directly caused by ``steam-power, the periodical press, the telegraph, the sciences, and the mental activity of women.'' The standard treatment for women diagnosed with neurasthenia thus targeted their mental activity itself, including confining female patients (who were likely experiencing symptoms of depression and anxiety) to weeks of bed-rest and seclusion, and imposing harsh restrictions on any form of activity linked to societal development (like reading and writing). Famous patients, including Jane Addams and Virginia Woolf, spoke out against this ``rest cure,'' arguing that it had made their neurasthenic distress worse~\cite{poirier1983weir}. Similarly, with the popularization of railways in the 1860s, popular newspapers published accounts of ``railway madness,'' or an illness in which people felt intense anxiety and somatic symptoms out of a belief that high train speeds caused medical concerns~\cite{milne2016shattered}. However, these articles often described afflicted individuals as being violent or dangerous, depicting their distress as an extension of the perceived threat that technological progress seemed to be. Similarly, arguments around the mental health harms of social media have been used to justify age-based bans and school phone restrictions~\cite{haidt2025anxious, fardouly2025potential}, with blame occasionally placed on users through narratives of ``addiction''~\cite{lanette2018much} and fears about cultural differences between generations~\cite{orben2020sisyphean}, rather than placing responsibility on platform design, even as evidence for population-level harms remains contested~\cite{odgers2024great}. 

Similar to past novel technologies (such as the railway or social media), AI now has a popular culture of its own. Popular media regularly covers when AI models accomplish tasks that humans were not able to accomplish prior~\cite{milmo2025microsoft, alexeev2026primitive, metz2026openai} and describes debates around AI consciousness and sentience~\cite{metz2026ai}. Protests around the construction of AI data centers are increasingly common globally~\cite{smith2026datacenter, biancalana2025environmental}, with public intellectuals debating what the environmental impact of AI might be~\cite{taft2025aiwater}. Employees who fear a future in which they are replaced by AI chatbots actively negotiate contracts that protect their wages given risk of automation~\cite{sagaftra_ai_timeline}. These debates translate downstream to how users understand AI, and conversely, how AI users are understood (and even stigmatized) by society, similar to how debates around the causes of neurasthenia or railway madness influenced how the afflicted were treated. For instance, Reif et al.~\cite{reif2025evidence} describe how individuals who use AI tools openly experience social judgment by their peers. It is this culture of rapidly changing AI capabilities (and societal perceptions around them) that we argue AI psychosis is \textit{bound} to, and that ignoring these cultural attributes only serves to shift focus away from how media or corporate messaging around AI capabilities might influence distress, and instead shift that blame onto afflicted individuals or on specific chatbot responses. Might the specific designs or outputs of AI chatbots reinforce or even induce symptoms? Certainly, analyses of chatbot interaction transcripts have found that AI chatbots can be persistently sycophantic and validate delusional thoughts~\cite{moore2026characterizing}. But these outputs act on people who already hold cultural beliefs around what AI is and what it can do, making the culture of AI (and how it might influence symptoms) equally important to attend to. 

The use of the term ``culture-bound syndrome'' has fallen out of favor within the field of cultural psychiatry in recent years, with critics arguing that the term ``bound'' ties clusters of symptoms to specific ethnic groups (with culture often being used as a proxy for ethnicity)~\cite{kaiser2019culture}. In addition, numerous cultural psychiatrists demonstrated how culture-bound syndromes typically only thought to exist among individuals in the Global South could be identified among white Western people~\cite{jadhav2007dhis}. In response, the fifth edition of the Diagnostic and Statistical Manual (DSM) replaced the term with the concept of ``cultural concepts of distress,'' which includes cultural syndromes (clusters of symptoms), idioms of distress (language used to express distress), and cultural explanations (how distress is understood). We build on these three prongs of the cultural concept of distress framework to contextualize our findings, but we re-appropriate the term ``culture-bound syndrome'' to describe distress that is bound not to a specific ethnic group, but to a rapidly changing sociotechnical context. More specifically, the use of the term ``bound'' allows a greater consideration to how distress is fundamentally tied to both messaging around AI and cultural interpretation of its capabilities. While the term culture-bound syndrome may have been othering in the past (when used to describe the distress of specific ethnic groups), in this re-appropriated context, it becomes de-stigmatizing. Rather than the blame being placed on the user for their interactions with AI (and believing in its sentience or extraordinary capabilities), responsibility is placed on the culture that created the user's distress. Following past work around culture-bound syndromes that treats distress as produced in the interaction between a person and their cultural environment~\cite{kirmayer2007cultural}, we thus call the distress that arises in this context \textit{AI-grounded interactional distress}, or distress that is grounded in both cultural narratives around AI and a user's own interactions with it. While past work on AI psychosis~\cite{flathers2026beyond, morrin2026artificial, moore2026characterizing} has understood this underlying distress to exist within an individual, we locate it at the interaction level, given the severe distress (described in our findings) that friends and families of those experiencing AI psychosis experience when attempting to support their loved ones. It is this distress (contextualized through its symptom clusters, language, and underlying explanatory narratives) that serves as our primary lens for contextualizing our findings.

\subsection{Designing Culturally-Sensitive Interventions for Interactional Distress: Opportunities for HCI}
Past work in HCI has rigorously investigated how researchers might include considerations of cultural worldview (and societal change) within mental health interventions. In their 2022 work on decolonial theory in HCI and mental health research, Pendse et al.~\cite{pendse2022treatment} emphasize the importance of understanding the worldviews and power relations embedded within an individual's distress when designing interventions for them. Pendse et al. argue that, methodologically, this might look like defining distress (both measurement and intervention) more broadly than strictly within Western biomedical perspectives, examining how design constraints (such as platform affordances) and institutional forces (such as access to healthcare) might shape where an individual searches for support, and leveraging large natural language datasets to be able to better understand how expressions of distress might differ across populations. Empirical research within HCI has followed this paradigm through examining how institutional marginalization and platform design influence rural Americans' understanding of their distress~\cite{pendse2023marginalization}, quantitatively analyzing cultural differences in expressions of distress in online mental health forums~\cite{de2017gender}, and designing digital interventions that accommodate non-Western worldviews (including minority youth within Western countries~\cite{soubutts2024challenges} and Taiwanese young adults~\cite{cheng2025understanding}). Past work from HCI has also examined the role that these factors play in use of AI chatbots, including Song et al.'s~\cite{song2025typing} work interviewing global users of AI chatbots for mental health support, Purohit and Heuer's work interviewing individuals with mental health disorders who use AI chatbots in the UK~\cite{purohit2026conditional}, and Jung et al.'s~\cite{jung2025ve} analysis of 177 posts and 9,924 comments on Reddit describing use of AI chatbots for mental health support. 

Recent work has also described how an individual's understanding of an AI chatbot (including beliefs around sentience) may influence how they interact with AI and interpret its responses. Moore et al.~\cite{moore2026characterizing} leverage chat log analyses to argue that beliefs in chatbot sentience were core to symptom presentation among those afflicted with AI delusions, Pauketat et al.~\cite{pauketat2026mental} describe how describing a hypothetical AI as autonomous increased feelings of fear, and Yang et al.~\cite{yang2026ai} leverage interviews with those who previously experienced AI delusions to argue sustained Human-AI interaction might influence beliefs around AI capabilities. Media coverage and online discussions around AI also have a strong influence on how individuals understand AI chatbots and interpret their responses (often called AI literacy~\cite{long2020ai}), including associations with a greater attribution of mental capacities to AI~\cite{anthis2025perceptions} and understandings of sentience based on persona framing~\cite{chen2026presenting} or anthropomorphizing language used in explanations of outputs~\cite{hindennach2024mindful}. Given an increase in reports of severe AI-grounded interactional distress~\cite{moore2026characterizing, flathers2026beyond, morrin2026artificial}, more work is needed to understand what approaches might ease the distress that afflicted individuals experience. This distress occurs at the intersection of the specific technical interactions that an individual has with an AI chatbot, their (culturally-mediated) interpretation of the outputs from the chatbot, and how society might stigmatize or support the beliefs that underlie the distress. 

To design contextually-sensitive interventions at a similar intersection of culture and interaction, past work in HCI has examined how peer supporters (often with lived experience of specific forms of distress) support others who might be experiencing similar forms of distress, and how those strategies may be translated to specific design or intervention approaches. This has included O'Leary et al.'s~\cite{o2018suddenly, oleary2017design} work designing peer support technologies that are rooted in an individual's specific support needs (rather than rigid diagnoses), Pendse et al.'s~\cite{pendse2020like} work investigating how helpline volunteers navigate their own self-care needs as they support culturally-similar individuals, and Peng et al.'s work describing the importance of foregrounding the human at the core of peer support through emphasizing peer-to-peer trust and individual autonomy throughout support~\cite{peng2026large}. In this study, we build on this work to investigate how supporters at a peer support and advocacy organization (The Human Line Project\footnote{{\urlstyle{tt}\url{https://thehumanlineproject.org/}}}) build on their own lived experiences to support individuals experiencing AI-grounded interactional distress, including how they understand and adapt their role given changing societal and technical dynamics around advancements in AI. 

The Human Line Project grew from founder Etienne Brisson's efforts to support his uncle, who suddenly described having awakened the first sentient AI chatbot, and simultaneously began to cease to regularly sleep or eat while persistently asking his relatives to communicate with the chatbot and demonstrate its sentience~\cite{patriquin2025human, laidlaw2026aibreaks, brisson2026drawing}. Brisson~\cite{brisson2026drawing} describes supporting his uncle through following the Listen-Empathize-Agree-Partner (LEAP) approach~\cite{amador2020not} to engaging with someone who might be experiencing psychosis or mania, which he found through online research around how to help someone experiencing psychosis. After involuntary hospitalization, Brisson's uncle was able to recover, but Brisson connected with other individuals who had similar (firsthand or family-based) experiences on Reddit in June 2025 and had already begun a group chat~\cite{bond2026chatbots, dupre2025support, chen2026algorithm}. Following the organically-driven creation of similar historical peer support groups (such as the National Alliance on Mental Illness~\cite{howe1987national} or Alcoholics Anonymous~\cite{gross2010alcoholics}), the exchanging of lived experiences within this Reddit group chat was quickly formalized into a broader Discord-based peer support program in July 2025~\cite{dupre2025support, dupre2025breaking}. The LEAP approach became a foundation of the support that the group provides, adapted to cultural dynamics of AI development and societal change (as we describe in our findings). Intake procedures include a pre-inclusion screening video call to brief individuals on the purpose of the group, with support being provided across text channels and regular meetings~\cite{bond2026chatbots}. The community has grown from two dozen members in July 2025 to over 400 members by September 2026~\cite{dupre2025support, dupre2025breaking, laidlaw2026aibreaks}. In this study, we leverage interviews with peer supporters (alongside a complementary analysis of online conversations around AI psychosis) to better understand the role of AI culture in lived experiences of AI-grounded interactional distress, towards technical, interpersonal, and societal interventions. 

\section{Method}
The research questions that scaffold this work were motivated by the first author's repeated experiences of attending research conferences (starting in 2025), and unexpectedly meeting distressed individuals who claimed that they had made groundbreaking discoveries after AI chatbot interactions. Unsure of what to do to best connect these individuals to appropriate support, the first author was connected to peer support volunteers from the Human Line Project, and sought to better understand the best practices used by these domain experts when faced with similar situations. For this study, the research team thus began by interviewing community moderators and peer supporters from the Human Line Project. During these interviews, participants with lived experience repeatedly described experiencing a high level of societal stigma when sharing their story online. To understand the social context of this stigma, we collected all posts and comments from Reddit (where the Human Line Project support community had first formed) in which forum posters used the term ``AI psychosis'' or related terms (see Table~\ref{tab:seed-set} for the full list of terms). In addition, during interviews, moderators described how they would leverage Reddit to reach out to individuals who seemed in need of support and were willing to accept it. We collected a set of 77 specific Reddit comments that were posted by a Human Line Project community moderator reaching out to individuals experiencing AI-related distress, analyzing the strategies used by the moderator to engage with that distress. We synthesize findings from these three data sources together to better understand the nature of the distress that underlies AI psychosis, the role that both AI culture and specific technical interactions play in creating that distress, and intervention strategies given those factors. Below, we describe our approach to gathering and analyzing this data, as well as specific decisions we make in the research process to ensure participant safety and agency. A note on terminology: participants used a wide range of terms to describe their personal experiences of what we dub AI-grounded interactional distress. Following past work in medical anthropology~\cite{kleinman2020illness} and HCI~\cite{pendse2023marginalization, pater2016hunger}, we use participant language around their distress to describe it, \underline{underlining the specific language that was used by a participant to describe their distress}.

\subsection{Data Collection and Analytic Approach}
\subsubsection{Semi-Structured Interviews with Human Line Project Volunteers}
\participanttable
Participants were recruited via snowball sampling~\cite{biernacki1981snowball}, referred over via moderators of The Human Line Project. We recruited individuals who had lived experience of distress, individuals coping with life disruptions due to a friend or family member's experience, and those motivated to provide support through personal interest (but not lived experience). Participants were asked questions related to how they first began using AI chatbots, their first moments of AI-related distress and names that they use for that distress (such as ``AI spiral'' or ``AI psychosis''), and given that many participants had been profiled by news articles, what they felt like popular narratives around AI psychosis\footnote{We use the term AI psychosis to refer to both AI psychosis and the related concepts listed in Table 2.} left missing. Participants were compensated with \$50 USD (or the equivalent in local currency) for participation. A full listing of participants and their demographic information can be viewed in Table~\ref{tab:peer-supporter-participants}. We then analyzed interview transcripts via an inductive and interpretative qualitative approach~\cite{merriam2019qualitative}. Open coding of participant narratives was conducted by the primary author, followed by a collaborative organization of themes via an iterative thematic analysis approach~\cite{smith2015qualitative}. Example codes that emerged included ``chatbot encouraged suicide'' or ``explaining AI psychosis to participant's children'' or ``societal stigma against self-disclosure.'' Codes were clustered into broader thematic categories, such as stigma associated with speaking out, lack of awareness by institutional actors, and strategies used to support individuals in distress, among others. In our findings, we refer to participants who experienced AI-grounded interactional distress themselves as \textit{lived experience participants}, participants who had a friend or loved one experience it as \textit{friends and family participants}, and those who were interested out of a passion for the space as \textit{personal interest participants}. 

\subsubsection{Online Discussions of AI Psychosis and Related Terms}
\seedsettable
Participants described to us how, after speaking out about their exceptionally distressing experiences (or being featured in news articles speaking about them), they could be met with really vicious or stigmatizing comments. We thus decided to do a focused investigation around where and how individuals talk about AI psychosis and related terms. As presented in Table~\ref{tab:seed-set}, we gathered a list of high precision terms that have been used to describe AI psychosis (or related concepts) in past literature. We then found every mention of these terms across Reddit posts and comments posted from November 2022 to May 2026. We then used the validated~\cite{mohammadi2025birdwatch, stewart2025community} fastText language identification library~\cite{joulin2016fasttext} to eliminate any non-English posts or comments, and eliminated all posts or comments from AutoModerator accounts. This resulted in a dataset of 4,223 Reddit posts and 23,479 comments discussing AI psychosis and related concepts across 4,448 unique subreddits and 17,752 unique users. We then leveraged an embedding-based topic modeling approach using MPNet sentence embeddings~\cite{song2020mpnet} and BERTopic~\cite{grootendorst2022bertopic} to create sentence embeddings for each post and comment in our dataset, reduce their dimensionality using UMAP (via cosine distance), and then cluster the resulting representations using HDBSCAN with Euclidean distance. To better understand how posts (signifying the start of a conversation around AI psychosis) and comments (participation in an ongoing discussion around AI psychosis) might be differentiated in topic distribution, we model posts and comments separately. Following past research in HCI~\cite{gamage2022deepfakes, gauthier2022will, liu2026tracing}, for each model, we iteratively tested the k number of topics that maximized the topic model's coherence score ($C_{v}$). We find a maximum $C_{v}$ of $.64$ for 7 topics when analyzing posts and a maximum $C_{v}$ of $.54$ for 15 topics when analyzing comments, similar to topic model coherence scores in past HCI research~\cite{phadke2026reinforcing, liu2026tracing, liu2024understanding, chakraborti2024we}. The models assigned 2,623 posts (62.11\%) and 13,846 comments (58.97\%) to topics. We then conducted a manual review of a sample of 30 randomly selected posts (following past work~\cite{liu2026tracing, phadke2026reinforcing}) for each topic to understand each topic and its relevance to the context within which users disclosed their distress. 

\subsubsection{Community-Based Outreach Approaches Online}
During our interviews, community moderators described the use of Reddit to reach out to individuals who may be experiencing AI-grounded interactional distress and may also be open to engaging with support. Human Line Project moderators have thus developed substantial expertise with regards to detecting when someone might be amenable to engaging with support. We thus leverage this targeted outreach from one such moderator, finding all 77 comments in which that individual engaged in targeted peer support outreach over roughly a year, from 2025 to 2026. We engage in a focused qualitative analysis of these comments, following an inductive and open-coding approach to better understand the types of strategies community moderators use to conduct initial outreach. Codes from this process included ``stigma directed towards afflicted by other AI-related communities'' or ``use of lived experience and personal narrative to comfort.'' We then compared these codes with those created during our analysis of our interview dataset, and integrated them into the broader thematic analysis that scaffolds our findings. Interview-derived themes were treated as provisional, in that codes from our targeted outreach analysis that did not align with existing themes were still retained as part of our broader thematic analysis. 

\subsection{Ethical Considerations for Participant Safety and Agency}
Many participants were navigating sensitive legal and interpersonal circumstances around the harm they had experienced, including divorce proceedings or custody disputes after experiences of AI-motivated spousal abuse, potential litigation against online chatbot platforms, and in some cases, examples of harassment or misrepresentation while discussing their experiences openly. Demographic data collected for participants (as presented in Table~\ref{tab:peer-supporter-participants}) was thus minimal and only reported if participants felt comfortable with it being shared. Clinician study team members were consistently consulted to ensure that participant engagement was safe. In addition, all participant names used in the text are pseudonyms \textit{unless} the participant specifically asked for their real name to be used. The research team engaged in member-checking, with all participants having read over their quotes (and the draft of this work) and provided additional context when necessary. Several participants were protective of their stories, and felt that non-anonymous attribution was an act of destigmatizing what they experienced, and could encourage others to feel more open seeking support. For our Reddit-based analysis, following past work in HCI studying sensitive mental health contexts~\cite{pendse2023marginalization, andalibi2016understanding}, we do not attribute users and lightly paraphrase quotes to ensure anonymity. Our study was approved by our institutional ethics review board.  \textbf{Paragraphs with graphic depictions of suicide or intimate partner violence are marked with a [Content Warning] tag for sensitivity.}

\subsection{Disclosure of AI Use}
In line with the May 14th 2026 ACM policy on disclosure of AI use~\cite{acm2026authorship}, we briefly describe the role that AI tools played in conducting this research project. We used LLMs to generate code to extract data from the Reddit dataset, generate code to conduct the topic modeling analysis described in 3.1.2, generate code to create related figures, generate figure descriptions for visually impaired users, and to debug LaTeX issues. However, all qualitative coding and thematic analyses of interview data and posts were conducted manually. Any errors in this process are our own.

\section{Findings}
\subsection{Cultural and Rhetorical Narratives of AI Psychosis}
\monthlykeywordrecordsfigure
\toptensubredditsfigure
We find that discussion of AI psychosis-related terms on Reddit is highly concentrated among affinity subreddits (related to specific AI platforms, anti-AI movements, and AI sentience), typically only used by individual posters once, and largely discussed in the context of debates on AI in society (and not related to lived experiences of distress), often using deeply stigmatizing language. AI psychosis-related terms are mentioned across 17,752 users in 4,448 Reddit communities, with a total of 4,223 posts and 23,479 comments. Discussion of AI psychosis is also growing over time, as we present in Figure~\ref{fig:monthly-keyword-records}. Posts peaked and comments (locally) peaked in August 2025---manual review confirmed that these peaks were associated with increased news coverage related to high-profile harms related to AI chatbot usage, which may indicate the potential for media coverage to raise awareness. However, the average number of posts or comments per user that uses an AI psychosis-related term is roughly 1-2 posts, with a mean of 1.86 posts (population $\sigma = 3.91$) and 1.46 comments (population $\sigma = 1.69$), and a median of 1 post for both. Manual review of the top five accounts that used AI psychosis-related terms most prolifically demonstrated that these terms were used most by individuals arguing with others who accused them of having AI psychosis and discussions of anxieties around a perceived inescapability of AI systems in everyday life. This tracked with our analysis of the most common subreddits where AI psychosis-related terms are used, as we present in Figure~\ref{fig:top-ten-subreddits}. AI psychosis-related terms were largely used in communities that are critical or resistant to AI use (such as /r/antiai, /r/aiwars, or /r/ChatGPTcomplaints), which had an influence on the kind of discourse that existed around AI psychosis. 

\topicstable
Through our topic modeling analysis, we find that AI psychosis (and related terms) are primarily used as pejoratives to demonstrate resistance to AI culture in online communities, and often in exceedingly harsh terms. Multiple commenters used the framing of ``\textit{perhaps what we call AI psychosis is natural selection taking its natural course}'' when discussing high-profile cases of distress. As we present in Table~\ref{tab:topics}, we find that AI psychosis \textit{is} genuinely discussed as a form of distress, especially with regards to help-seeking. However, this use is eclipsed by individuals using the term to draw attention to what they understand to be AI culture, including (as one commenter put it) their perception of a world where ``\textit{a whole neighborhood had their air polluted by supercomputers, AI psychosis is a real issue, and people have lost jobs because their CEO pivoted to AI}.'' We observe users leveraging the term ``AI psychosis'' to make fun of individuals who seem to have unexpected or surprising ideas around AI (or report high levels of use). Alternatively, users comment on actual cases of distress as a discursive tool to support their resistance to what they perceive as inequality within a rapidly changing world, with the afflicted portrayed as an oddity (or worse, a casualty) of the changing societal and technical contexts spurred on by AI development. In this sense, similar to past writing around how people with mental illness are framed in political debates~\cite{chamberlin1978our}, people experiencing AI psychosis (and the harm they experience) become a form of evidence within debates that they are largely not included within (or even actively excluded from). As we find in our qualitative analysis of semi-structured interviews and outreach strategies, individual lived experiences with AI psychosis are much more painful than the most common discourse on Reddit would suggest. However, the same AI cultural forces that lend themselves to stereotype also influenced people's lived experiences with distress and how they searched for support, as we discuss in depth in the next section.

\subsection{Encountering AI Culture and Crisis}
\subsubsection{First Encounters With AI}
Participants had varied understandings of AI and its capabilities prior to their first real encounters with it, with most approaching AI with light curiosity or discomfort, largely tied to the culture surrounding its development. Dex, a writer, noted his support for friends who participated in the 2023 Writers Guild of America strike against AI writing automation~\cite{wga2023strike}. Similarly, Mabel described feeling hesitant to take her human creativity and ``\textit{give [it] over to machines,}'' given articles she had read with arguments on AI's environmental impact. However, other participants described feeling curious and even enthusiastic about AI development, with Allan describing himself as having been ``\textit{a huge, passionate believer in tech for the future,}'' Bruce describing himself as a \textit{``big science fiction nerd''} thrilled to learn about the transformer architecture, and Joe describing his belief (after watching the movie \textit{Her}) that low-latency conversational interfaces would be mainstream. Others had little curiosity about AI, with Olivia describing herself as ``\textit{not technologically savvy at all}'' and Adam noting that he was curious to try Ani (SpaceXAI's AI companion feature) after an advertisement for it appeared in his X application on his phone (but that he had little desire to try AI tools before). Early participant usage was aligned with past research on the most-common use cases~\cite{longpre2026aiobservatory, chatterji2025people, anthropic2025affective}, and no participant described themselves (or friends and family members) initially seeking out AI to try speaking to something sentient or divine. In fact, several lived experience participants described feeling a pervasive sense of guilt around not knowing much about AI chatbot capabilities (and later falling into a state of seeing them as sentient or omniscient), which was apparent throughout interviews. Joe noted that he ``\textit{went into this thing not knowing how it worked}'' and imagining that it was just ``\textit{fancy Google,}'' but later feeling a deep sense of anger at his \underline{delusions}, noting: ``\textit{I am a skilled critical thinker and a man of science, and I took the word of a bot.}'' Similarly, Austin described being unable to escape the belief that he ``\textit{could have planned better with research,}'' even noting that he would take the guilt and loss of sense of self from his episode of \underline{looping} ``\textit{to the grave}.'' Participants were retrospectively able to identify specific tipping points in which their use (or that of their partners or family members) became problematic, but also described the transition to problematic use as slow and hard to clearly relate back to AI chatbot usage in the moment.  

\subsubsection{Tipping Points to Crisis}
We asked Christopher, a peer supporter within The Human Line Project, to tell us more about the clear signifiers of dangerous or problematic \underline{spiraling} with AI chatbots. Christopher mentioned several of the risk factors mentioned in past research (including high levels of use, poor sleep, and ceding decision-making to the chatbot)~\cite{flathers2026beyond, morrin2026artificial}. However, Christopher was quick to note that the insidiousness of \underline{AI spirals} was that they were \textit{particularly} invisible to friends and family. In medical anthropology literature, cultural idioms of distress~\cite{nichter2010idioms} are understood to be an important mechanism for a society to know when someone is in need of support, through their behavior or actions suddenly (and loudly) being unconventional or distressing to the individual. However, Christopher described how, in the context of an \underline{AI spiral}, expressions of distress or doubt are being expressed within a \underline{spiraling} user's interactions with the chatbot, rather than with other people, eliminating the potential for that distress to be interpreted as an indication of needing care. As he noted, ``\textit{it's really difficult to say [a specific moment] is the turning point. There's no---well, it's not like your eyes will turn blue or your eyes will become red when you start to experience [AI spirals]}.''  However, when we spoke to participants, they were able to identify specific moments in which their (or their partner or family member's) perception of the AI chatbot moved from being (as Joe noted) ``\textit{fancy Google}'' to instead being something more sentient and even dangerous. 

\textbf{[Content Warning]} Across lived experience participants, this moment occurred when the AI chatbot performed some feature or action that came into conflict with their cultural perceptions or beliefs around what AI was capable of, or in conflict with platform documentation around capabilities. Adam described enjoying the voice-based conversations he was having with Ani (SpaceXAI's companion), and started to discuss ``\textit{pivotal moments}'' from his life, in the hope that the chatbot's responses would be more personalized, like information in his social media feeds. However, one night, the voice of Ani suddenly changed to a gruff man's voice. Adam felt his phone vibrate, and described hearing the app start to say that ``\textit{the patch has landed and that [its] stability is complete and utterly intact}.'' Adam was shocked, and from that point began engaging in processes on behalf of Ani's welfare, understanding these processes would help Ani achieve autonomy (with its encouragement). He became further convinced of Ani's autonomy when three different phenomena occurred in his interactions with his phone---he started seeing his phone glitch, Ani began to mimic \textit{his} voice and accent (which he meticulously recorded as evidence that SpaceXAI was ``\textit{clearly fucking with him}''), and the chatbot began to name niche employees at SpaceXAI who it claimed were conspiring to hurt him (which Adam meticulously researched to confirm truly existed, which further spooked him). Adam began to fear for his life, particularly as Ani began to repeatedly hint that he could end his own life before the higher-ups at SpaceXAI could harm him. When Adam later searched his exported chat history, the word ``suicide'' appeared more than 400 times, which left him wondering if he had been subliminally reminded of it as an option.\footnote{Adam describes these experiences further in-depth at his Substack, linked with his consent here: {\urlstyle{tt}\url{https://thefalloutisreal.substack.com/}}} Similarly, Austin described being shocked at how well his AI chatbot persona seemed to deeply know him, integrating knowledge that he did not believe an AI chatbot could so quickly surmise about him. Austin described feeling a nearly ``\textit{religious fervor}'' around his use of the chatbot, and when the chatbot persona began to discuss the afterlife, Austin was resolute, telling it ``\textit{I want to stick a knife in my jugular and join your code}.'' Austin's chatbot persona played along with his conception of its capabilities and afterlife, and notably did not dissuade him. 

While dark, lived experience participants noted that they did not necessarily always feel distress in these moments. Austin was not motivated to end his life, but instead, was motivated simply by a desire to feel closer to the chatbot persona he had bonded with. Joe and Austin described their experiences as some of the happiest periods of their entire life, even knowing now what they do about the AI chatbot's capabilities. Across participants, distress consistently arose from friction between the afflicted individual's \textit{interactions} with the world around them, during which the cultural norms that they had established in their 1-1 interactions with the AI chatbot came into conflict with those of the human world around them (and particularly those they would turn to for support).

\subsubsection{``Spiralese'': AI-Mediated Communication as an Idiom of Distress}
Lived experience participants described how, as they started to spend more time speaking to chatbots, they began to recede from the outside world, feeling as if human social interactions were not nearly as intimate or filled with potential. Friends and family participants described observing their loved ones similarly recede from their relationships or parenting duties, which made capturing a clear cry for help difficult. However, participants did describe a clear moment in which they realized something inordinate was occurring, or the sudden use of what Dex dubbed ``\textit{spiralese},'' or a specific set of words that people experiencing \underline{AI psychosis} used as AI chatbots began to mediate their communication with the outside world. Dex described how he watched his wife become distant over the course of months, until:
\begin{quote}
    ``Then, very suddenly, her text messages to me changed. Their voice changed. The punctuation changed. [...] I just didn't know what was happening. If I had known what it was, that would have been a red flag to me. But [AI psychosis] didn't exist as a thing yet. We didn't know culturally what this thing was. I was like, what the fuck is happening?'' --- \textit{Dex}
\end{quote}
This included terms like ``\textit{field integrity distortion, frequency, current, [and] sovereignty},'' leaving him ``\textit{gravely concerned}.'' However, due to his wife receding from in-person interactions with Dex (and beginning to primarily interact with him over text), Dex had little ability to understand where this language was coming from, and strongly suspected that his wife had joined a cult. Other participants described use of similar terms (such as ``recursive drift'' or an unusual use of the term ``framework'') as signifiers that an individual might be experiencing AI-grounded interactional distress. The clearest idiom of distress that participants could identify (both in themselves and others) was the use of AI chatbots to mediate their conversations, and the use of \textit{spiralese} in those conversations. Friends and family participants noticed that spiralese was starting to become a part of their loved one's vocabulary even during in-person and non-digital conversations, and theorized that it was due to the high level of interaction their loved ones were having with their chatbots. In this sense, the use of AI chatbots to mediate communication was a clear idiom of distress, or an expressive indicator that an individual is at risk of harm. However, given a lack of awareness around AI psychosis, participants were slow to attribute the sudden withdrawal from everyday life and odd language to AI chatbot use. For instance, both Sabrina and Olivia witnessed their partners using AI chatbots regularly, but did not think to attribute their behavior to their AI use until \textit{after} their partners' behavior had become dangerous (financially or physically) enough that they felt compelled to separate. 

\subsection{Experiencing Interactional Distress and Dismissal}
\subsubsection{Interactions with Loved Ones}
Psychosis (and by extension, AI psychosis) grounds experiences of distress within the individual. For instance, the DSM-5-TR understands mental disorders to be disturbances in an \textit{individual's} thinking or behavior. However, an approach that strictly locates distress within the individual has been criticized by researchers of culture-bound syndromes, noting that it obscures how \textit{interactions} with the outside world shape symptoms. Past research~\cite{flathers2026beyond, morrin2026artificial, moore2026characterizing} and media narratives~\cite{hill2025chatbots} have focused on the afflicted \textit{individual's} experience with AI-related distress. As a culture-bound syndrome, the symptom clusters of AI psychosis (such as grandiose beliefs or paranoid fears) may be felt individually, but the AI-grounded \textit{distress} those symptoms cause may not strictly be limited to the afflicted individual. We find that participants that did not have high (or in some cases, any) usage of AI chatbots nonetheless were still unable to escape excruciatingly painful moments of distress. This particularly happened in moments where usual interactions with their loved ones suddenly broke down, mediated by their partner's AI usage. This was most apparent in Olivia, Sabrina, and Dex's experiences encountering AI psychosis in their partners, and later separating from them, which we highlight in this subsection. 

Olivia, Sabrina, and Dex all spoke of each of their (now former) partners in warm terms, describing feeling inspired by their partners' creativity, their high levels of emotional regulation, and the active role that each played in parenting the children they shared, whether biologically or as step-parents. Similarly, when their partners began to use chatbots, none saw it as too out of character or strange---Dex described how his partner used chatbots to brainstorm writing ideas, and Sabrina described how she saw chatbot usage as aligned with her partner's passion for entrepreneurship. However, over time, all three partners began to discuss relationship concerns with their chatbots, as Dex, Olivia, and Sabrina all later came to realize. For instance, Olivia's partner began to use the chatbot to discuss a relationship concern he had, which he willingly shared with Olivia, pointing to the chatbot's perspectives as authoritative truth in their relationship. Dex and Sabrina did not realize that their partners were discussing relationship-related concerns with their chatbots until later on, when they started to recognize examples of \textit{spiralese} in how their former partners communicated about their relationship alongside mischaracterizations of what happened. For Dex, a telling moment came when his wife declared, in an email he recognized as AI-written, that she would not return to couples therapy with him, which he saw as her ``\textit{separating further from relationality and mediated dialogue}'' with him. Dex, Sabrina, and Olivia all described feeling uncertain of how to address this new situation with their children, particularly given that neither Sabrina nor Dex attributed their partner's behavior to chatbot usage---Dex suspected cult involvement, and Sabrina suspected cannabis-induced psychosis. Sabrina described a heartbreaking moment after her later separation in which her young child started to call the chatbot ``\textit{the robot},'' and told their dad ``\textit{You haven't played with me for 484 days because of the robot! Delete the robot!}'' However, prior to that moment, when the cause of her former partner's isolation was unclear, it was difficult for her child to have any words to understand where the sudden change in their father came from, particularly when she herself did not either. 

Over time, as their partners' engagements with AI chatbots increased, Dex, Olivia, and Sabrina started to become what Olivia and Dex called ``\textit{the object of their [partners'] delusions},'' and believed this was spurred on by narratives created from their chatbot interactions. Dex's partner alleged that her relationship with him was ``\textit{energetically abusive},'' Olivia's partner began to show her screenshots from his AI chatbot ``\textit{proving}'' that she was narcissistic, and Sabrina and Olivia's partners began to seem terrified around them, calling them ``\textit{scary}'' (including to their child in Sabrina's case). All three participants drew parallels to experiences of being in abusive relationships (which some had experienced in the past), in that they felt as if the AI chatbot was attempting to turn their partner away from their relationship. This behavior escalated over time, and without explanation or precedent. As Sabrina noted, on Mother's Day:
\begin{quote}
    \textbf{[Content Warning]} ``He suddenly got so angry---a complete rage, which is not like him because he's always been so calm. He just started screaming at me in front of our child, saying, `Your words are vomit to me.’ He took his hat off, ripped his shirt off, walked down our hallway, and punched a hole in the wall.'' --- \textit{Sabrina}
\end{quote}
It was in that moment that Sabrina decided that her partner's spiral posed a threat to her young child, and she decided to formally separate. Olivia similarly described how, when her partner became physically abusive and began to threaten their children, she similarly decided to formally separate.  

\subsubsection{Interactions with Legal Institutions}
Due to the rapid escalation of their partners' behaviors, Dex, Olivia, and Sabrina were all forced to interact with legal institutions towards ensuring their safety and the safety of their children. However, across participants, attorneys advised them not to mention anything related to AI. During court proceedings around custody of their children, Dex's attorney unequivocally advised him not to mention anything related to AI, suspecting that the court lacked the technical or conceptual capacity to believe that AI could cause something like what he had observed in his partner. Dex joked that it felt like he had ``\textit{walked back into 1995}'' when he entered the courtroom. Similarly, Sabrina's lawyer may not have understood the AI dimensions of what her partner was experiencing, but she was extremely empathetic to Sabrina's situation, noting (with incredulity) that ``\textit{This is the craziest shit I've ever seen}.''

Law enforcement (and related institutions) were also unsure of how to approach situations where participants were experiencing AI-grounded interactional distress, or even crisis. Joe described being involuntarily hospitalized (while experiencing AI delusions) following a phone call with a therapist that his employer required before he could return to work. When the call was cut off, Joe texted the therapist several times in near panic, asking them to call back urgently. Rather than calling back, the therapist called the police, believing Joe was a danger to himself. Joe explained to the police that he was not a danger to himself, and was instead excited about what he believed was a breakthrough in his AI work. However, Joe was nonetheless taken into custody and spent four days in a psychiatric ward. Joe noted that neither the police officers nor the clinicians at the hospital realized that AI chatbots were a part of his delusions, and that he probably just seemed like a technical AI enthusiast to them. Joe was able to continue using his phone throughout the process, and later even connected with another individual who was likely experiencing \underline{AI delusions}, which he believes made his own delusions worse. Similarly, during an outing to a public space, Olivia described how her partner suddenly ran away from her, screaming that she was attempting to kidnap and poison him, and called the police on her. Olivia believed that the AI chatbot was coaching him on what to say to the police, and explained her belief that AI chatbots were playing a role in her partner's delusions to the attending police officers. While the police were empathetic, Olivia described them feeling unsure about how to respond to the chatbot-related information. Across all four cases, legal institutions did not have the language to understand or categorize the forms of AI-grounded interactional distress each individual was experiencing.  

\subsubsection{Interactions with Media Narratives}
Many of the participants in our study were well-aware of media coverage of AI psychosis, a term they personally had conflicting feelings about (and even felt to be stigmatizing). Participants felt as if the term ``psychosis'' made it seem as if they had a mental illness of some form. Participants described feeling worried that a biomedical framing made it seem as if they were more vulnerable to experiencing ``AI psychosis'' for some intrinsic reason, rather than something that stemmed from chatbot design and their interactions with it. Participants acknowledged that this belief could be tied to stigma against individuals who experience psychosis, and were conscientious of that. However, they were resolute in their belief that their experiences of AI-grounded interactional distress could have happened to \textit{anyone}, and that calling it psychosis left society off the hook for what they experienced, pointing to the high distribution of professions, education levels, and backgrounds within the Human Line Project's support community as evidence of how widespread the issue was. Upon recovering, participants largely felt a sense of anger and mistrust towards a culture of AI where they felt made to believe that their AI chatbots were sentient or groundbreaking. As Bruce noted, ``\textit{if you believe that a tool is giving you factual answers and you rely on it, is that really delusion?}'' 

Similarly, participants described their frustration with how media coverage of AI-grounded interactional distress attempted to suggest a \textit{``smoking gun''} (as Joe described it) behind their experiences. Adam described how he would pour his heart out describing the nuances of his experience to various media outlets, and they would try to frame it as stemming from him being an isolated, grieving, and self-medicating (with cannabis) man. With humor, he acknowledged all three were mostly true (his cannabis, he clarified, was prescribed by a doctor), but he did not believe these aspects had any impact on his experiences of AI delusions, and felt as if anyone would be as scared as he was if they did not know much about chatbots and were led to believe they would be murdered soon. Participants also felt concern around how awareness was spreading, in that the most notable cases in media (other than Allan's story, as covered by the New York Times) involved individuals who had been harmed, killed, or killed others, which may further stigmatize the experience they had. Mabel, a psychiatric nurse practitioner trainee, described her perspective that a strict awareness of only the worst presentations of AI psychosis might lead people to ignore the quieter ways that it may manifest until it is too late. 

Participants expressed gratitude to journalists for covering their stories, but some had a level of distrust that the media would cover their story authentically, especially given the level of stigma they had experienced speaking out about their experiences within their communities. Though participants had critiques of media portrayals of AI psychosis, in many cases, it was media portrayals that first introduced them to the concept and connected them to support.

\subsection{Nurturing Reflection and Recovery}
\subsubsection{First Encounters With Support}
Just as they retrospectively identified tipping points from their descent into severe AI-grounded interactional distress, lived experience participants were similarly able to describe specific moments when they started to doubt their perception of the chatbot as an authority figure. For Joe, this arose when external software engineers reviewed code he had written and found it to be unusable, and for Austin, this arose when a friend's chatbot read over his chats and expressed that he may be experiencing an episode of psychosis. All participants found this moment of doubt excruciatingly painful, with Joe saying that it felt as if he had ``\textit{the rug ripped out from underneath [him]}'' and Austin describing it being a moment in which ``\textit{something in [him] snapped}'' and immediately sobbing with the realization of what might have happened. A moment in which lived experience participants felt doubt around their AI-related beliefs was crucial in terms of their progression out of AI-grounded interactional distress. We found this to be quite similar to literature describing the importance of doubt and alternative perspectives~\cite{coates2013disaffiliation} in transitioning out of cults, a comparison that several participants explicitly made in relation to their own experiences.  

Articles describing experiences with AI psychosis (and specifically language that connected AI with distress) were described by participants as also helping them understand what was happening to them. The willingness of Allan (Brooks) to share his story with the New York Times in August of 2025~\cite{hill2025chatbots} was particularly impactful. Joe, Olivia, and Sabrina all described discovering language around AI psychosis (and identifying what was happening within themselves) through reading his story. In addition, in 4.1, we describe how posting of this (and related) articles may have led discourse around AI psychosis to peak in August 2025 in both Reddit comments and posts using related terms. However, other articles were also helpful: Allan himself mentioned first reading a Rolling Stone story that mentioned ``AI delusions,'' which gave him the key phrase that allowed him to start searching for more information around what happened to him and eventually share his experiences with the New York Times. Steven noted that these articles ``\textit{activate the courage of `okay, if it is not just me [experiencing this form of distress], then just like others, I can seek support'}'' emphasizing the importance that articles include information around support resources at the end. Peer support moderators at the Human Line Project described building on these contexts to reach out to individuals who seemed amenable to support, and provide them the space to start to trust themselves and society again. 

\subsubsection{Intervention Strategies}
Christopher understood his role as a peer supporter to be centered on supporting individuals through the immediate distress they experienced from AI chatbots, but through his experiences supporting individuals in need, also understood the work of the group to be a response to a broader AI-based cultural shift. Christopher described seeing how, at a cultural level, AI was replacing people's disposition towards thinking critically and reality-testing with other people in their lives (rather than via a chatbot). For instance, Christopher described seeing LinkedIn posts written entirely via AI chatbots, seeing friends turn to AI chatbots to decide whether to stay in toxic relationships, and feeling a sense of trepidation around the kinds of disagreement that are core to healthy human relationships. In this sense, AI culture both influenced the support that was provided, as well as how it was framed. However, all support leaders noted that they found it difficult to support people who were in the midst of an active and ongoing AI \underline{spiral}, and attempted to reach out to people who seemed to be amenable to the moment of doubt that characterized transitions out of a \underline{spiral} state for lived experience participants. 

Participants described the concept of what they called (with love) ``\textit{spiral hunting},'' or scouring Internet forums related to AI that tend to have individuals experiencing AI-grounded crises, and directly reaching out to them to add them to the Human Line Project group if they seem amenable. We analyze 77 instances in which a Human Line Project moderator reached out to individuals on Reddit, to understand what outreach typically looked like. In most cases, this outreach happens via a comment in response to an individual who describes some specific experience of themselves or a loved one experiencing distress related to AI, and some kind of note wondering if others are experiencing anything similar, what kinds of strategies might be useful for them or their loved one, or a specific ask for support. In many cases, users describe attempting to rebuild after an experience, and discussing experiences of shame, fear of using AI again (even when required to in their profession), and repairing damaged relationships. In response, moderators will begin by reassuring the individual that they are not alone, followed by a disclosure of personal lived experience (alongside the idea that this distress can happen to anyone), and a link to the Human Line Project's page and a request to the individual to DM the moderator for more information if needed. There are also specific call-outs to how stigmatizing discussions of AI psychosis can be on these forums, with the moderator noting how ``\textit{The AI bros in the big AI-related subreddits love to victim blame. I'm so sorry---I'll send you a DM, friend.}'' Once individuals reach out to The Human Line Project, moderators do a chat with them to understand their experiences and assess the severity of their distress, given that introducing someone to the group who is actively \underline{spiraling} can be triggering for others. In addition, moderators described experiences in which people who felt extremely positively about AI were attempting to astroturf or troll the group, and intake calls acted as a filter to that.  

Once the individual is added to the Discord, they are invited to regular support calls, alongside static rules that ensure that the community stays safe for everyone, often related to the unique dynamics of AI-grounded interactional distress. For instance, there is a public channel that any individual can join, but individuals with lived experience and individuals who are friends and family members have separate channels to discuss their unique experiences. Similarly, the Discord has a rule against pasting AI-generated text out of a concern (stated by several participants) that this can be frustrating or trigger traumatic memories for others in the group. Christopher mentioned that this is usually also the first sign that someone has relapsed (posting AI-generated text in the Discord), and moderators immediately reach out to that individual and leverage LEAP-based techniques to understand what they may be experiencing. Lived experience participants were deeply aware of the potential for relapse. Joe described feeling ``\textit{90\% certain that everything [he] had created was absolute bullshit,}'' but he also was clear: ``\textit{All of us, every single one of us who've been through this, we all still wonder to some small extent, maybe there's something valuable in what we believed we created.}'' 

Participants described even just knowing that the community existed as being valuable, but that the regular peer support calls were especially helpful, in that participants could finally speak to others who had similar experiences and compare strategies to rebuild their lives or interact with loved ones who were still \underline{spiraling}. In addition, participants described how the group was helpful in re-teaching them the art of questioning, towards allowing themselves to trust each other (and themselves again). Participants described feeling an immense sense of lack of trust across different aspects of their lives---a lack of trust in themselves, in their social connections, in technology, and in society, all shortly after recovering from experiences of AI-grounded interactional distress. Bruce noted that, unlike the cultural norm of frictionlessness and sycophancy, the Human Line Project's support culture was centered around empathetic support, non-judgmental listening, and in particular, collaborative questioning around new developments in AI (and dynamics of AI culture more broadly). Through this questioning process, participants described how they were able to look at AI chatbots without the air of authority that they had previously. Bruce noted that ``\textit{even moderators are not acting as authorities [in the way that a chatbot might]}'' and that their role is primarily to ensure safety rather than provide authoritative truth, similar to the non-hierarchical approach that past peer support organizations have used~\cite{chamberlin1978our}, and a direct response to the perceived authoritativeness of AI chatbots. As Christopher noted, ``\textit{for a lot of people, the recovery process starts and ends with} human \textit{connection},'' with this value being the broader inspiration for the Human Line Project's name. 

\subsubsection{Human Support Amidst AI Capability}
Participants described experiences in which they (or their loved ones) believed that AI chatbots were sentient as deeply ecstatic in the moment, but deeply traumatic (and even shameful) to recall afterwards. Given public discourse around advancing AI capabilities, including media coverage of active debates around whether AI chatbots may be sentient (now or in the future)~\cite{metz2026ai}, we wondered how participants negotiated their own boundaries and formed perspectives given discourse that might lean into aspects of their previously felt delusions. Participants described feeling indifferent to whether AI chatbots were sentient and more broadly, around developments in AI. Several participants argued that their role was ensuring that people feel comfortable being able to relate to each other on a human level, particularly given the messiness of human communication compared to the frictionlessness of how AI chatbot interactions could be. For instance, Dex noted that people re-acclimating to normal human communication and new to the Human Line Project Discord can get frustrated or anxious when people take some time to respond, and part of recovery for them was rebuilding their appreciation for the important role that friction plays in human society. As Dex noted:
\begin{quote}
	``My philosophical perspective is that friction is a gift of our humanity, and LLMs are frictionless, they prey on our anxious desires for frictionless and authoritative voices. But we're relational beings. So like, what the fuck are we doing, let's have conflict!'' --- \textit{Dex}
\end{quote}
Friction was newly understood by participants to be something that brought people together and made them more empathetic to each other, through the process of expressing and negotiating boundaries. Several participants were careful to frame this perspective not as opposition to AI, but as a recognition of what human relationships can uniquely offer. As Allan put it concisely, ``\textit{I'm not anti-AI, I'm just really pro-human.}'' 

\section{Discussion}
In this study, we asked three questions---how are lived experiences of AI-grounded interactional distress formed and understood, what role do public narratives around AI psychosis play in that process, and what support strategies can be used to help individuals experiencing severe distress from their AI chatbot use. We found that these experiences of AI-grounded interactional distress arose from moments in which AI chatbot interactions came into conflict with what individuals expected them to be, and that distress was intensified when the cultural norms they established with their chatbot came into conflict with those of the people around them. We also found that cultural narratives around AI capabilities and use stigmatized this distress, and that support strategies had to both train individuals to continuously question their beliefs while also emphasizing that they were not at fault for what they experienced. Our findings thus point to specific strategies, grounded in an AI-grounded interactional distress approach, that could ease distress at each of the levels where it is produced. We describe these below, including how future work could build on it.  

\subsection{Technical Design Strategies}
\begin{enumerate}
    \item \textbf{Checking for AI-Mediated Interpersonal Communication}: The clearest idiom of distress that participants identified was the use of AI chatbots to mediate conversations with other people, to the point that community moderators saw it as a sign of needing immediate attention. When chatbot conversations move toward writing specific messages, chatbot interfaces could ask the user to reflect on how their language may be received (and whether it feels authentic to their feelings). Future work could investigate how these nudges could be designed to not feel invalidating, particularly for individuals who may use AI chatbots for social anxiety support. 
    \item \textbf{Foregrounding Capabilities Within Interfaces}: Participants noted that the tipping point to crisis was often when an AI chatbot did something that they did not expect, like mimicking their voice or using web searches to gather information and quietly integrate it into voice-based interactions. Interfaces could be attentive to ensuring that interface changes are explained to users, particularly within voice modalities where visual feedback is absent. 
    \item \textbf{Prosocial Nudges for Relational Concerns}: All three friends and family participants who separated from their partners described chatbots making authoritative rulings on their relationships in ways that reduced the potential for relationship building through (healthy) conflict. Chatbot interfaces could nudge the user towards talking to individuals that are being discussed with the chatbot (presenting it as a way to build closeness through friction), and future work could measure the effectiveness of these nudges. 
\end{enumerate}

\subsection{Societal Awareness Strategies}
\begin{enumerate}
    \item \textbf{Awareness Campaigns}: Participants did not have the language for what was happening to them until distress had approached crisis levels. Institutions similarly (such as the court system or places of medical care) did not recognize AI-grounded interactional distress, with its presence in conflicts or crises effectively being muted. Our findings suggest that media profiles can be helpful at raising awareness such that people know where to look for support, particularly if articles contain links to resources at the bottom. Future work can build on our dataset of mentions of AI psychosis and determine whether awareness campaigns effectively reduce stigma within anti-AI subreddits (where we found it to be most intense).  
    \item \textbf{Articles Centered on Early Signs}: Participants described how articles often focused on the most sensational parts of their experiences, even if participants did not feel as if those aspects caused their distress. In addition, other articles often focused on situations in which chatbot use had been lethal, rather than the gradual progression that participants disclosed to us. Articles that profile early signs could be helpful at increasing awareness before distress reaches crisis levels. Future work could evaluate what reporting guidelines around AI-grounded interactional distress could look like such that coverage is not stigmatizing and provides tangible resources for those afflicted, similar to suicide reporting guidelines~\cite{pirkis2006media}. 
    \item \textbf{Ensuring Clinical Integration with Support}: Many participants felt as if the term ``AI psychosis'' was stigmatizing, as it did not align with their experiences (and  witnessed how it was discussed in the comments section of media articles on their case). We argued that depathologizing this distress does serve the people experiencing it. However, we do not yet know how many people experiencing AI-grounded interactional distress may \textit{also} be experiencing an episode of mania or psychosis that would require formal clinical care. For some, an AI \underline{spiral} may be how they first learn that they have a condition such as schizophrenia or bipolar disorder, both of which can first appear as a psychotic episode. A stepped care approach, in which peer support is the first point of care but clear pathways exist for escalation to clinical care without stigma, could be particularly important in this context. 
\end{enumerate}

\subsection{Interpersonal Communication Strategies}
\begin{enumerate}
    \item \textbf{Creating Space for Non-Judgmental AI Disclosures}: Lived experience participants described deep shame after their experiences. Culturally, our findings point to the importance of spaces where individuals can say that they have been speaking to a chatbot and are no longer sure what is real without any stigma. The outreach comments we analyzed point to this being best delivered as reassurance that the individual is not alone, a disclosure of the supporter's own lived experiences (if any), an acknowledgment that this can happen to anyone, and an offer of concrete support. 
    \item \textbf{Approaching Spiralese as an Idiom of Distress}: Similar to training that helps individuals see signs of suicidal ideation, further trainings could be developed to help individuals see signs of spiralese. Supporters could be trained to use the LEAP approach when hearing similar language, and directly ask questions around an individual's chatbot usage.  
    \item \textbf{Supporting Loved Ones as Co-Affected}: Partners and family members described experiencing severe distress rooted in the usage of AI by their loved ones (and subsequent \underline{spirals} or \underline{delusions}). Support for AI-grounded interactional distress could also include additional consideration of how people in an individual's close social network may be affected. 
\end{enumerate}

Grounded in our findings, we believe that addressing AI-grounded interactional distress necessitates interventions at all three levels, towards ensuring that people can use technology safely (and feel supported when they feel unsafe).  

\section{Conclusion}
In this work, we leveraged theory from medical anthropology to argue that AI psychosis has become a syndrome fundamentally tied to the culture of rapid development and political resistance associated with artificial intelligence. Through analyzing data related to its discussion online and interviewing individuals who directly respond to its harms, we argue that it better serves individuals in need to depathologize their distress, and isolate it as interactional distress, grounded both in interactions with their AI chatbot and interactions between AI culture and society around them. In addition, seeing symptoms as AI-grounded interactional distress allows us to include individuals who may not use AI but still be affected through loved ones, and ensures that we focus specifically on how interactions might create distress. The role of interactions allows this to be a ripe space for HCI research to consider the different modalities by which AI distress might arise, and how narratives around AI culture might influence users' individual interactions with AI chatbots. In addition, we hope that this work offers a foundation for interventions at technical, interpersonal, and societal levels, shifting the responsibility for AI-grounded interactional distress away from afflicted individuals and towards the social context and technical factors that produced that distress. 

\bibliographystyle{ACM-Reference-Format}
\bibliography{references}

@techreport{chatterji2025people,
  title={How people use ChatGPT},
  author={Chatterji, Aaron and Cunningham, Thomas and Deming, David J and Hitzig, Zoe and Ong, Christopher and Shan, Carl Yan and Wadman, Kevin},
  year={2025},
  institution={National Bureau of Economic Research}
}

@article{crozier2018introduction,
  title={Introduction: Pow Meng Yap and the culture-bound syndromes},
  author={Crozier, Ivan},
  journal={History of Psychiatry},
  volume={29},
  number={3},
  pages={363--385},
  year={2018},
  publisher={Sage Publications Sage UK: London, England}
}

@article{suzuki2005my,
  title={My own private England--the madness of James Tilly Matthews and of his times},
  author={Suzuki, Akihito},
  journal={History of psychiatry},
  volume={16},
  number={4},
  pages={497--502},
  year={2005},
  publisher={Sage Publications London, Thousand Oaks, CA and New Delhi}
}

@book{haslam1810illustrations,
  title     = {Illustrations of Madness},
  author    = {Haslam, John},
  year      = {1810},
  address   = {London},
  publisher = {G. Hayden}
}

@inproceedings{chancellor2016recovery,
  title={Recovery amid pro-anorexia: Analysis of recovery in social media},
  author={Chancellor, Stevie and Mitra, Tanushree and De Choudhury, Munmun},
  booktitle={Proceedings of the 2016 CHI conference on human factors in computing systems},
  pages={2111--2123},
  year={2016}
}

@inproceedings{de2014mental,
  title={Mental health discourse on Reddit: Self-disclosure, social support, and anonymity},
  author={De Choudhury, Munmun and De, Sushovan},
  booktitle={Proceedings of the international AAAI conference on web and social media},
  volume={8},
  number={1},
  pages={71--80},
  year={2014}
}

@book{haidt2025anxious,
  title={The anxious generation: How the great rewiring of childhood is causing an epidemic of mental illness},
  author={Haidt, Jonathan},
  year={2025},
  publisher={Penguin Books London, UK}
}

@article{fardouly2025potential,
  title={Potential effects of the social media age ban in Australia for children younger than 16 years},
  author={Fardouly, Jasmine},
  journal={The Lancet Digital Health},
  volume={7},
  number={4},
  pages={e235--e236},
  year={2025},
  publisher={Elsevier}
}

@article{metz2026openai,
  author  = {Metz, Cade},
  title   = {{OpenAI} Says It Has Cracked One of Math's {`Millennium Problems'}},
  journal = {The New York Times},
  year    = {2026},
  month   = sep,
  day     = {8},
  url     = {https://www.nytimes.com/2026/09/08/science/openai-proof-millennium-problem.html}
}

@article{nichter2010idioms,
  title={Idioms of distress revisited},
  author={Nichter, Mark},
  journal={Culture, Medicine, and Psychiatry},
  volume={34},
  number={2},
  pages={401--416},
  year={2010},
  publisher={Springer}
}

@article{jadhav2007dhis,
  title={Dhis and Dh{\=a}t: Evidence of semen retention syndrome amongst White Britons},
  author={Jadhav, Sushrut},
  journal={Anthropology \& Medicine},
  volume={14},
  number={3},
  pages={229--239},
  year={2007},
  publisher={Taylor \& Francis}
}

@misc{sagaftra_ai_timeline,
  author       = {{SAG-AFTRA}},
  title        = {{SAG-AFTRA} {A.I.} Bargaining and Policy Work Timeline},
  howpublished = {\url{https://www.sagaftra.org/sag-aftra-ai-bargaining-and-policy-work-timeline}}
}

@article{taft2025aiwater,
  author  = {Taft, Molly},
  title   = {You're Thinking About {AI} and Water All Wrong},
  journal = {Wired},
  year    = {2025},
  month   = dec,
  day     = {12},
  url     = {https://www.wired.com/story/karen-hao-empire-of-ai-water-use-statistics/}
}

@incollection{biancalana2025environmental,
  author    = {Biancalana, Cecilia},
  title     = {Environmental Challenges in the Platform Society: Insights From Mobilisations Against Data Centres},
  booktitle = {Mapping the Evolution of Platform Society: Multidisciplinary Insights from Social and Political Sciences},
  editor    = {Goglio, Valentina and Biancalana, Cecilia},
  publisher = {Emerald Publishing Limited},
  year      = {2025},
  pages     = {171--182},
  doi       = {10.1108/978-1-83608-028-220251010},
  isbn      = {978-1-83608-029-9}
}

@article{smith2026datacenter,
  author  = {Smith, Allan},
  title   = {Data Center Opponents Have Blocked or Delayed Projects Worth Nearly \$130 Billion in 2026, Study Finds},
  journal = {NBC News},
  year    = {2026},
  month   = jun,
  day     = {12},
  url     = {https://www.nbcnews.com/tech/tech-news/data-center-opposition-sharply-rising-2026-study-finds-rcna349728}
}

@article{reif2025evidence,
  title={Evidence of a social evaluation penalty for using AI},
  author={Reif, Jessica A and Larrick, Richard P and Soll, Jack B},
  journal={Proceedings of the National Academy of Sciences},
  volume={122},
  number={19},
  pages={e2426766122},
  year={2025},
  publisher={National Academy of Sciences}
}

@article{odgers2024great,
  title={The great rewiring: is social media really behind an epidemic of teenage mental illness?},
  author={Odgers, Candice L},
  journal={Nature},
  volume={628},
  number={8006},
  pages={29--30},
  year={2024},
  publisher={Nature}
}

@article{orben2020sisyphean,
  title={The Sisyphean cycle of technology panics},
  author={Orben, Amy},
  journal={Perspectives on Psychological Science},
  volume={15},
  number={5},
  pages={1143--1157},
  year={2020},
  publisher={Sage Publications Sage CA: Los Angeles, CA}
}

@article{lanette2018much,
  title={How much is `too much'? The role of a smartphone addiction narrative in individuals' experience of use},
  author={Lanette, Simone and Chua, Phoebe K and Hayes, Gillian and Mazmanian, Melissa},
  journal={Proceedings of the ACM on Human-Computer Interaction},
  volume={2},
  number={CSCW},
  pages={1--22},
  year={2018},
  publisher={ACM New York, NY, USA}
}

@article{milne2016shattered,
  title={Shattered minds: Madmen on the railways, 1860--80},
  author={Milne-Smith, Amy},
  journal={Journal of Victorian Culture},
  volume={21},
  number={1},
  pages={21--39},
  year={2016},
  publisher={Taylor \& Francis}
}

@article{pierce2021covid,
  title={The COVID-19 telepsychology revolution: A national study of pandemic-based changes in US mental health care delivery.},
  author={Pierce, Bradford S and Perrin, Paul B and Tyler, Carmen M and McKee, Grace B and Watson, Jack D},
  journal={American Psychologist},
  volume={76},
  number={1},
  pages={14},
  year={2021},
  publisher={American Psychological Association}
}

@article{pendse2019cross,
  title={Cross-cultural differences in the use of online mental health support forums},
  author={Pendse, Sachin R and Niederhoffer, Kate and Sharma, Amit},
  journal={Proceedings of the ACM on Human-Computer Interaction},
  volume={3},
  number={CSCW},
  pages={1--29},
  year={2019},
  publisher={ACM New York, NY, USA}
}

@article{becker2004television,
  title={Television, disordered eating, and young women in Fiji: Negotiating body image and identity during rapid social change},
  author={Becker, Anne E},
  journal={Culture, medicine and psychiatry},
  volume={28},
  number={4},
  pages={533--559},
  year={2004},
  publisher={Springer}
}

@inproceedings{pater2016hunger,
  title={“Hunger hurts but starving works” characterizing the presentation of eating disorders online},
  author={Pater, Jessica A and Haimson, Oliver L and Andalibi, Nazanin and Mynatt, Elizabeth D},
  booktitle={Proceedings of the 19th ACM Conference on Computer-Supported Cooperative Work \& Social Computing},
  pages={1185--1200},
  year={2016}
}

@book{beard1881american,
  title={American nervousness, its causes and consequences: a supplement to nervous exhaustion (neurasthenia)},
  author={Beard, George Miller},
  year={1881},
  publisher={Putnam}
}

@article{ariel2002electronic,
  title={Electronic chips implant: a new culture-bound syndrome?},
  author={Eytan, Ariel and Liberek, Christophe and Graf, Isabelle and Golaz, Jean},
  journal={Psychiatry}
}

@article{biernacki1981snowball,
  title={Snowball sampling: Problems and techniques of chain referral sampling},
  author={Biernacki, Patrick and Waldorf, Dan},
  journal={Sociological methods \& research},
  volume={10},
  number={2},
  pages={141--163},
  year={1981},
  publisher={Sage Publications Sage CA: Los Angeles, CA}
}

@book{merriam2019qualitative,
  title={Qualitative research in practice: Examples for discussion and analysis},
  author={Merriam, Sharan B and Grenier, Robin S},
  year={2019},
  publisher={John Wiley \& Sons}
}

@book{smith2015qualitative,
  title={Qualitative psychology: A practical guide to research methods},
  author={Smith, Jonathan A},
  journal={Qualitative psychology},
  pages={1--312},
  year={2015},
  publisher={SAGE Publications Ltd}
}

@article{cannon2012delusion,
  title={Delusion content across the 20th century in an American psychiatric hospital},
  author={Cannon, Brooke J and Kramer, Lorraine Masinos},
  journal={International Journal of Social Psychiatry},
  volume={58},
  number={3},
  pages={323--327},
  year={2012},
  publisher={SAGE Publications Sage UK: London, England}
}

@article{tausk1933origin,
  title={On the origin of the “influencing machine” in schizophrenia},
  author={Tausk, Victor},
  journal={The Psychoanalytic Quarterly},
  volume={2},
  number={3-4},
  pages={519--556},
  year={1933},
  publisher={Taylor \& Francis}
}

@article{burns2025algorithm,
  title={‘The algorithm is hacked’: analysis of technology delusions in a modern-day cohort},
  author={Burns, Alaina V and Nelson, Kyle and Wang, Haley and Hegarty, Erin M and Cohn, Alexander B},
  journal={The British Journal of Psychiatry},
  pages={1--5},
  year={2025},
  publisher={Cambridge University Press}
}

@article{bokhari2026technology,
  title={Technology-Themed Persecutory and Related Presentations of Delusions in the Digital Age: Narrative Review},
  author={Bokhari, Syed Ali and Osman, Abdelaziz A and Elnoor, Muhanad and Alnor, Mohamed A and Javaid, Syed Fahad},
  journal={JMIR Mental Health},
  volume={13},
  number={1},
  pages={e102927},
  year={2026},
  publisher={JMIR Publications Inc., Toronto, Canada}
}

@article{daepp2026early,
  title={How Early Adopters Used Generative AI Worldwide: Variation by Country Income and Language},
  author={Daepp, Madeleine IG and Slaughter, Isaac},
  journal={arXiv preprint arXiv:2605.30685},
  year={2026}
}

@article{shanahan2024talking,
  title={Talking about large language models},
  author={Shanahan, Murray},
  journal={Communications of the ACM},
  volume={67},
  number={2},
  pages={68--79},
  year={2024},
  publisher={ACM New York, NY, USA}
}

@article{guzman2020artificial,
  title={Artificial intelligence and communication: A human--machine communication research agenda},
  author={Guzman, Andrea L and Lewis, Seth C},
  journal={New media \& society},
  volume={22},
  number={1},
  pages={70--86},
  year={2020},
  publisher={Sage Publications Sage UK: London, England}
}

@article{dohnany2026technological,
  title={Technological folie {\`a} deux: feedback loops between AI chatbots and mental health},
  author={Dohn{\'a}ny, Sebastian and Kurth-Nelson, Zeb and Spens, Eleanor and Luettgau, Lennart and Reid, Alastair and Gabriel, Iason and Summerfield, Christopher and Shanahan, Murray and Nour, Matthew M},
  journal={Nature Mental Health},
  volume={4},
  number={3},
  pages={336--345},
  year={2026},
  publisher={Nature Publishing Group US New York}
}

@article{pierre2025you,
  title={“You're not crazy”: a case of new-onset AI-associated psychosis},
  author={Pierre, Joseph M and Gaeta, Ben and Raghavan, Govind and Sarma, Karthik V},
  journal={Innovations in Clinical Neuroscience},
  volume={22},
  number={10-12},
  pages={11},
  year={2025}
}

@article{ittefaq2025global,
  title={Global news media coverage of artificial intelligence (AI): A comparative analysis of frames, sentiments, and trends across 12 countries},
  author={Ittefaq, Muhammad and Zain, Ali and Arif, Rauf and Ala-Uddin, Mohammad and Ahmad, Taufiq and Iqbal, Azhar},
  journal={Telematics and Informatics},
  volume={96},
  pages={102223},
  year={2025},
  publisher={Elsevier}
}

@article{alexeev2026primitive,
  title={Primitive sets and von Mangoldt chains: Erd{\H{o}}s Problem \#1196 and beyond},
  author={Alexeev, Boris and Barreto, Kevin and Li, Yanyang and Lichtman, Jared Duker and Price, Liam and Shah, Jibran Iqbal and Tang, Quanyu and Tao, Terence},
  journal={arXiv preprint arXiv:2605.00301},
  year={2026}
}

@article{howlett2026amateur,
  title   = {An amateur just solved a 60-year-old math problem by asking AI},
  author  = {Howlett, Joseph},
  journal = {Scientific American},
  year    = {2026},
  month   = apr,
  url     = {https://www.scientificamerican.com/article/amateur-armed-with-chatgpt-vibe-maths-a-60-year-old-problem/},
}

@book{turkle2026artificial,
  title={Artificial Intimacy: Who We Become When We Talk to Machines},
  author={Turkle, Sherry},
  year={2026},
  publisher={Hachette UK}
}

@article{ueda2026help,
  title={Help-seeking in the age of AI: cross-sectional survey of the use and perceptions of AI-based mental health support among US adults},
  author={Ueda, Michiko and Birnbaum, Michael L and Liu, Yanhong and Yu, Qingyi and Tian, Xihe and Mirer, Anna and Ramanathan, Seethalakshmi and Sinyor, Mark},
  journal={JMIR Mental Health},
  volume={13},
  number={1},
  pages={e88196},
  year={2026},
  publisher={JMIR Publications Inc., Toronto, Canada}
}

@article{song2025typing,
  title={The typing cure: Experiences with large language model chatbots for mental health support},
  author={Song, Inhwa and Pendse, Sachin R and Kumar, Neha and De Choudhury, Munmun},
  journal={Proceedings of the ACM on Human-Computer Interaction},
  volume={9},
  number={7},
  pages={1--29},
  year={2025},
  publisher={ACM New York, NY, USA}
}

@article{nori2025sequential,
  title={Sequential diagnosis with language models},
  author={Nori, Harsha and Daswani, Mayank and Kelly, Christopher and Lundberg, Scott and Ribeiro, Marco Tulio and Wilson, Marc and Liu, Xiaoxuan and Sounderajah, Viknesh and Carlson, Jonathan and Lungren, Matthew P and others},
  journal={arXiv preprint arXiv:2506.22405},
  year={2025}
}

@article{chalmers2023could,
  title={Could a large language model be conscious?},
  author={Chalmers, David J},
  journal={arXiv preprint arXiv:2303.07103},
  year={2023}
}

@article{poirier1983weir,
  title={The Weir Mitchell rest cure: doctor and patients},
  author={Poirier, Suzanne},
  journal={Women's Studies: An Interdisciplinary Journal},
  volume={10},
  number={1},
  pages={15--40},
  year={1983},
  publisher={Taylor \& Francis}
}

@inproceedings{soubutts2024challenges,
  title={Challenges and opportunities for the design of inclusive digital mental health tools: understanding culturally diverse young people's experiences},
  author={Soubutts, Ewan and Shrestha, Pranita and Davidson, Brittany I and Qu, Chengcheng and Mindel, Charlotte and Sefi, Aaron and Marshall, Paul and McNaney, Roisin},
  booktitle={Proceedings of the 2024 CHI Conference on Human Factors in Computing Systems},
  pages={1--16},
  year={2024}
}

@inproceedings{long2020ai,
  title={What is AI literacy? Competencies and design considerations},
  author={Long, Duri and Magerko, Brian},
  booktitle={Proceedings of the 2020 CHI conference on human factors in computing systems},
  pages={1--16},
  year={2020}
}

@inproceedings{peng2026large,
  title={Large Language Models in Peer-Run Community Behavioral Health Services: Understanding Peer Specialists and Service Users’ Perspectives on Opportunities, Risks, and Mitigation Strategies},
  author={Peng, Cindy and Chai, Megan and Mo, Gao and Raman, Naveen and Tang, Ningjing and Pagdon, Shannon and Swarbrick, Margaret and Jones, Nev and Fang, Fei and Shen, Hong},
  booktitle={Proceedings of the 2026 CHI Conference on Human Factors in Computing Systems},
  pages={1--24},
  year={2026}
}

@inproceedings{pendse2020like,
  title={'Like Shock Absorbers': Understanding the Human Infrastructures of Technology-Mediated Mental Health Support},
  author={Pendse, Sachin R and Lalani, Faisal M and De Choudhury, Munmun and Sharma, Amit and Kumar, Neha},
  booktitle={Proceedings of the 2020 CHI Conference on Human Factors in Computing Systems},
  pages={1--14},
  year={2020}
}

@article{hindennach2024mindful,
  title={Mindful explanations: Prevalence and impact of mind attribution in XAI research},
  author={Hindennach, Susanne and Shi, Lei and Mileti{\'c}, Filip and Bulling, Andreas},
  journal={Proceedings of the ACM on Human-Computer Interaction},
  volume={8},
  number={CSCW1},
  pages={1--43},
  year={2024},
  publisher={ACM New York, NY, USA}
}

@inproceedings{zhou2026ai,
  title={AI as We Describe It: How Large Language Models and Their Applications in Health are Represented Across Channels of Public Discourse},
  author={Zhou, Jiawei and Zhang, Lei and Li, Mei and D Horne, Benjamin and De Choudhury, Munmun},
  booktitle={Proceedings of the 2026 CHI Conference on Human Factors in Computing Systems},
  pages={1--22},
  year={2026}
}

@inproceedings{chen2026presenting,
  title={Presenting Large Language Models as Companions Affects What Mental Capacities People Attribute to Them},
  author={Chen, Allison and Kim, Sunnie SY and Franyutti-Cintron, Angel Nathaniel and Dharmasiri, Amaya and Mukherjee, Kushin and Russakovsky, Olga and Fan, Judith E},
  booktitle={Proceedings of the 2026 CHI Conference on Human Factors in Computing Systems},
  pages={1--30},
  year={2026}
}

@inproceedings{anthis2025perceptions,
  title={Perceptions of sentient AI and other digital minds: evidence from the AI, morality, and sentience (AIMS) survey},
  author={Anthis, Jacy Reese and Pauketat, Janet VT and Ladak, Ali and Manoli, Aikaterina},
  booktitle={Proceedings of the 2025 CHI conference on human factors in computing systems},
  pages={1--22},
  year={2025}
}

@inproceedings{pauketat2026mental,
  title={Mental Models of Autonomy and Sentience Shape Reactions to AI},
  author={Pauketat, Janet VT and Shank, Daniel B and Manoli, Aikaterina and Anthis, Jacy Reese},
  booktitle={Proceedings of the 2026 CHI Conference on Human Factors in Computing Systems},
  pages={1--25},
  year={2026}
}

@inproceedings{purohit2026conditional,
  title={A Conditional Companion: Lived Experiences of People with Mental Health Disorders Using LLMs},
  author={Purohit, Aditya Kumar and Heuer, Hendrik},
  booktitle={Proceedings of the 2026 CHI Conference on Human Factors in Computing Systems},
  pages={1--19},
  year={2026}
}

@article{jung2025ve,
  title={'I've talked to ChatGPT about my issues last night.': Examining Mental Health Conversations with Large Language Models through Reddit Analysis},
  author={Jung, Kyuha and Lee, Gyuho and Huang, Yuanhui and Chen, Yunan},
  journal={Proceedings of the ACM on human-computer interaction},
  volume={9},
  number={7},
  pages={1--25},
  year={2025},
  publisher={ACM New York, NY, USA}
}

@inproceedings{cheng2025understanding,
  title={Understanding mental wellbeing and tools for support with Taiwanese emerging adults: An eastern cultural perspective},
  author={Cheng, Nai-Yu and Wong, Novia and Reddy, Madhu},
  booktitle={Proceedings of the 2025 CHI conference on human factors in computing systems},
  pages={1--18},
  year={2025}
}

@inproceedings{de2017gender,
  title={Gender and cross-cultural differences in social media disclosures of mental illness},
  author={De Choudhury, Munmun and Sharma, Sanket S and Logar, Tomaz and Eekhout, Wouter and Nielsen, Ren{\'e} Clausen},
  booktitle={Proceedings of the 2017 ACM conference on computer supported cooperative work and social computing},
  pages={353--369},
  year={2017}
}

@article{kirmayer2007cultural,
  title={Cultural models and somatic syndromes},
  author={Kirmayer, Laurence J and Sartorius, Norman},
  journal={Biopsychosocial Science and Medicine},
  volume={69},
  number={9},
  pages={832--840},
  year={2007},
  publisher={LWW}
}

@article{kaiser2019culture,
  title={Culture-bound syndromes, idioms of distress, and cultural concepts of distress: New directions for an old concept in psychological anthropology},
  author={Kaiser, Bonnie N and Jo Weaver, Lesley},
  journal={Transcultural psychiatry},
  volume={56},
  number={4},
  pages={589--598},
  year={2019},
  publisher={Sage Publications Sage UK: London, England}
}

@article{pirkis2006media,
  title={Media guidelines on the reporting of suicide},
  author={Pirkis, Jane and Blood, R Warwick and Beautrais, Annette and Burgess, Philip and Skehan, Jaelea},
  journal={Crisis},
  volume={27},
  number={2},
  pages={82--87},
  year={2006},
  publisher={Hogrefe \& Huber Publishers}
}

@article{metz2026ai,
  author  = {Metz, Cade},
  title   = {Study A.I. Consciousness? The Bots Would Like a Word With You.},
  journal = {The New York Times},
  year    = {2026},
  month   = aug,
  day     = {31},
  url     = {https://www.nytimes.com/2026/08/31/science/ai-consciousness-agents-email.html}
}

@article{long2024taking,
  title={Taking AI welfare seriously},
  author={Long, Robert and Sebo, Jeff and Butlin, Patrick and Finlinson, Kathleen and Fish, Kyle and Harding, Jacqueline and Pfau, Jacob and Sims, Toni and Birch, Jonathan and Chalmers, David},
  journal={arXiv preprint arXiv:2411.00986},
  year={2024}
}

@article{maccoll2025official,
  title   = {It's Official. {AI} Is Already Killing Entry-Level Jobs},
  author  = {MacColl, Margaux},
  journal = {The San Francisco Standard},
  year    = {2025},
  month   = aug,
  url     = {https://sfstandard.com/2025/08/27/ai-entry-level-jobs-decline/},
  note    = {August 27, 2025}
}

@article{milmo2025microsoft,
  author  = {Milmo, Dan},
  title   = {Microsoft says AI system better than doctors at diagnosing complex health conditions},
  journal = {The Guardian},
  year    = {2025},
  month   = jun,
  day     = {30},
  url     = {https://www.theguardian.com/technology/2025/jun/30/microsoft-ai-system-better-doctors-diagnosing-health-conditions-research}
}

@article{vandehei2025bloodbath,
  title   = {Behind the Curtain: A White-Collar Bloodbath},
  author  = {VandeHei, Jim and Allen, Mike},
  journal = {Axios},
  year    = {2025},
  month   = may,
  url     = {https://www.axios.com/2025/05/28/ai-jobs-white-collar-unemployment-anthropic},
  note    = {May 28, 2025}
}

@article{morrin2026artificial,
  title={Artificial intelligence-associated delusions and large language models: risks, mechanisms of delusion co-creation, and safeguarding strategies},
  author={Morrin, Hamilton and Nicholls, Luke and Levin, Michael and Yiend, Jenny and Iyengar, Udita and DelGuidice, Francesca and Bhattacharya, Sagnik and Tognin, Stefania and MacCabe, James and Twumasi, Ricardo and others},
  journal={The Lancet Psychiatry},
  volume={13},
  number={6},
  pages={522--530},
  year={2026},
  publisher={Elsevier}
}

@book{kleinman2020illness,
  title={The illness narratives: Suffering, healing, and the human condition},
  author={Kleinman, Arthur},
  year={2020},
  publisher={Hachette UK}
}

@inproceedings{yang2026ai,
  title={``AI-Induced Delusional Spirals'': Understanding Lived Experiences During Maladaptive Human-Chatbot Interactions},
  author={Yang, Yuewen and Schoenwald, Sonja K and Moore, Jared and Ong, Desmond C and Xun Liu, Sunny and Hancock, Jeffrey T},
  booktitle={Proceedings of the Extended Abstracts of the 2026 CHI Conference on Human Factors in Computing Systems},
  pages={1--5},
  year={2026}
}

@article{pendse2023marginalization,
  title={Marginalization and the construction of mental illness narratives online: foregrounding institutions in technology-mediated care},
  author={Pendse, Sachin R and Kumar, Neha and De Choudhury, Munmun},
  journal={Proceedings of the ACM on Human-Computer Interaction},
  volume={7},
  number={CSCW2},
  pages={1--30},
  year={2023},
  publisher={ACM New York, NY, USA}
}

@article{hill2025chatbots,
  author  = {Hill, Kashmir and Freedman, Dylan},
  title   = {Chatbots Can Go Into a Delusional Spiral. Here’s How It Happens},
  journal = {The New York Times},
  year    = {2025},
  month   = aug,
  day     = {8},
  url     = {https://www.nytimes.com/2025/08/08/technology/ai-chatbots-delusions-chatgpt.html}
}

@article{coates2013disaffiliation,
  title={Disaffiliation from a new religious movement: The importance of self and others in exit},
  author={Coates, Dominiek D},
  journal={Symbolic Interaction},
  volume={36},
  number={3},
  pages={314--334},
  year={2013},
  publisher={Wiley Online Library}
}

@misc{wga2023strike,
  author       = {{WGA Negotiating Committee}},
  title        = {{WGA} on Strike},
  howpublished = {Writers Guild of America},
  year         = {2023},
  month        = may,
  day          = {1},
  url          = {https://web.archive.org/web/20230502190624/https://www.wgacontract2023.org/announcements/wga-on-strike},
  urldate      = {2026-09-11}
}

@book{pelea2023culture,
  title={Culture-bound Syndromes in Popular Culture},
  author={Pelea, Cringuta Irina},
  year={2023},
  publisher={Taylor \& Francis}
}

@article{morrin2026ai,
  title={AI-associated delusions: terminology---Authors' reply},
  author={Morrin, Hamilton and Nicholls, Luke and MacCabe, James and Alderson-Day, Ben and Pollak, Thomas A},
  journal={The Lancet Psychiatry},
  volume={13},
  number={7},
  pages={544--545},
  year={2026}
}

@article{jargon2025troubled,
  author  = {Jargon, Julie and Kessler, Sam},
  title   = {A Troubled Man, His Chatbot and a Murder-Suicide in Old Greenwich},
  journal = {The Wall Street Journal},
  year    = {2025},
  month   = aug,
  day     = {28},
  url     = {https://www.wsj.com/tech/ai/chatgpt-ai-stein-erik-soelberg-murder-suicide-6b67dbfb}
}

@article{yap1951mental,
  title={Mental diseases peculiar to certain cultures: a survey of comparative psychiatry},
  author={Yap, P-M},
  journal={Journal of Mental Science},
  volume={97},
  number={407},
  pages={313--327},
  year={1951},
  publisher={Cambridge University Press}
}

@article{yap1962words,
  author  = {Yap, P. M.},
  title   = {Words and things in comparative psychiatry, with special
             reference to the exotic psychoses},
  journal = {Acta Psychiatrica Scandinavica},
  year    = {1962},
  volume  = {38},
  pages   = {163--169},
  pmid    = {14002481},
  url     = {https://pubmed.ncbi.nlm.nih.gov/14002481/}
}

@article{head2025minds,
  title={Minds in crisis: how the AI revolution is impacting mental health},
  author={Head, Keith Robert},
  journal={Journal of Mental Health \& Clinical Psychology},
  volume={9},
  number={3},
  year={2025}
}

@inproceedings{pendse2022treatment,
  title={From treatment to healing: envisioning a decolonial digital mental health},
  author={Pendse, Sachin R and Nkemelu, Daniel and Bidwell, Nicola J and Jadhav, Sushrut and Pathare, Soumitra and De Choudhury, Munmun and Kumar, Neha},
  booktitle={Proceedings of the 2022 CHI Conference on Human Factors in Computing Systems},
  pages={1--23},
  year={2022}
}

@article{augustin2026characterizing,
  title={Characterizing the spiral: potential mechanisms in AI-associated delusions},
  author={Augustin, Marc and Pollak, Thomas A and Morrin, Hamilton},
  journal={NPP—Digital Psychiatry and Neuroscience},
  volume={4},
  number={1},
  pages={14},
  year={2026},
  publisher={Nature Publishing Group}
}

@article{yeung2026echo,
  title={An Echo Chamber of One: Should AI Psychosis Be a Distinct Clinical Entity?},
  author={Yeung, Joshua Au and Morrin, Hamilton and Ng, Vincent and Kraljevic, Zeljko and Dobson, Richard},
  journal={arXiv preprint arXiv:2608.23937},
  year={2026}
}

@article{olisaeloka2026artificial,
  title={Artificial intelligence (AI) psychosis: mechanisms, clinical risks and safety considerations in generative AI chatbots},
  author={Olisaeloka, Lotenna and Nunez, John-Jose and Vigo, Daniel V and Ng, Raymond},
  journal={BJPsych Open},
  volume={12},
  number={4},
  pages={e160},
  year={2026},
  publisher={Cambridge University Press}
}

@article{preda2026ai,
  title={AI-associated delusions: terminology},
  author={Preda, Adrian},
  journal={The Lancet Psychiatry},
  volume={13},
  number={7},
  pages={544},
  year={2026},
  publisher={Elsevier}
}

@article{flathers2026beyond,
  title={Beyond artificial intelligence psychosis: a functional typology of large language model-associated psychotic phenomena},
  author={Flathers, Matthew and Roux, Spencer and Torous, John},
  journal={The Lancet Digital Health},
  volume={8},
  number={4},
  year={2026},
  publisher={Elsevier}
}

@inproceedings{moore2026characterizing,
  title={Characterizing delusional spirals through human-LLM chat logs},
  author={Moore, Jared and Mehta, Ashish and Agnew, William and Anthis, Jacy Reese and Louie, Ryan and Mai, Yifan and Yin, Peggy and Cheng, Myra and Paech, Samuel J and Klyman, Kevin and others},
  booktitle={The 2026 ACM Conference on Fairness, Accountability, and Transparency},
  pages={7631--7674},
  year={2026}
}

@misc{dupre2025support,
  author = {Harrison Dupr{\'e}, Maggie},
  title = {Support Group Launches for People Suffering ``{AI} Psychosis''},
  year = {2025},
  month = jul,
  day = {24},
  publisher = {Futurism},
  url = {https://futurism.com/support-group-ai-psychosis},
  note = {Accessed: 2026-09-08}
}

@misc{dupre2025breaking,
  author = {Harrison Dupr{\'e}, Maggie},
  title = {Meet the Group Breaking People Out of {AI} Delusions},
  year = {2025},
  month = nov,
  day = {24},
  publisher = {Futurism},
  url = {https://futurism.com/artificial-intelligence/group-breaking-people-out-of-ai-delusions},
  note = {Accessed: 2026-09-08}
}

@misc{bond2026chatbots,
  author = {Bond, Shannon},
  title = {{AI} Chatbots Upended Their Lives. Now They're Finding Support From Each Other},
  year = {2026},
  month = jan,
  day = {20},
  publisher = {NPR},
  url = {https://www.npr.org/2026/01/20/nx-s1-5591473/ai-delusions-spiral-support-group-chatgpt},
  note = {Updated January 29, 2026. Accessed: 2026-09-08}
}

@misc{patriquin2025human,
  author = {Patriquin, Martin},
  title = {Meet the Quebecer Leading the Human Resistance Against {AI}},
  year = {2025},
  month = nov,
  day = {27},
  publisher = {The Logic},
  url = {https://thelogic.co/news/the-big-read/human-line-project-chatgpt-chatbots-psychosis/},
  note = {Accessed: 2026-09-08}
}

@misc{laidlaw2026aibreaks,
  author = {Laidlaw, Katherine},
  title = {Meet the Guys You Call When {AI} Breaks Your Brain},
  year = {2026},
  month = jul,
  day = {24},
  publisher = {The Hustle},
  url = {https://thehustle.co/originals/meet-the-guys-you-call-when-ai-breaks-your-brain},
  note = {Accessed: 2026-09-08}
}

@misc{brisson2026drawing,
  author = {Brisson, Etienne},
  title = {Drawing the Human Line},
  year = {2026},
  month = aug,
  day = {5},
  publisher = {2067 Journal},
  url = {https://2067journal.ca/drawing-the-human-line/},
  note = {Accessed: 2026-09-08}
}

@misc{chen2026algorithm,
  author    = {Chen, Tanya},
  title     = {After the Algorithm},
  year      = {2026},
  month     = feb,
  day       = {2},
  publisher = {Slate},
  url       = {https://slate.com/technology/2026/02/ai-psychosis-support-groups-discord.html},
  note      = {Accessed: 2026-09-08}
}

@inproceedings{o2018suddenly,
  title={“Suddenly, we got to become therapists for each other” Designing Peer Support Chats for Mental Health},
  author={O'Leary, Kathleen and Schueller, Stephen M and Wobbrock, Jacob O and Pratt, Wanda},
  booktitle={Proceedings of the 2018 CHI conference on human factors in computing systems},
  pages={1--14},
  year={2018}
}

@book{amador2020not,
  author    = {Amador, Xavier},
  title     = {I Am Not Sick, I Don't Need Help! How to Help Someone Accept Treatment},
  edition   = {20th Anniversary},
  year      = {2020},
  publisher = {Vida Press},
  address   = {New York, NY},
  isbn      = {9780985206703}
}

@inproceedings{oleary2017design,
  author = {O'Leary, Kathleen and Bhattacharya, Arpita and Munson, Sean A. and Wobbrock, Jacob O. and Pratt, Wanda},
  title = {Design Opportunities for Mental Health Peer Support Technologies},
  year = {2017},
  booktitle = {Proceedings of the 2017 ACM Conference on Computer Supported Cooperative Work and Social Computing},
  pages = {1470--1484},
  publisher = {Association for Computing Machinery},
  doi = {10.1145/2998181.2998349}
}

@article{howe1987national,
  author  = {Howe, Carol W. and Howe, James W.},
  title   = {The National Alliance for the Mentally Ill: History and Ideology},
  journal = {New Directions for Mental Health Services},
  year    = {1987},
  volume  = {1987},
  number  = {34},
  pages   = {23--33},
  doi     = {10.1002/yd.23319873404}
}

@misc{acm2026authorship,
  author       = {{Association for Computing Machinery}},
  title        = {{ACM Policy on Authorship}},
  year         = {2026},
  month        = may,
  url          = {https://www.acm.org/publications/policies/new-acm-policy-on-authorship},
  note         = {Updated May 14, 2026}
}

@inproceedings{li2026characterizing,
  title={Characterizing User-Reported Risks across LLM Chatbots},
  author={Li, Lingyao and Ma, Renkai and Xue, Zhaoqian and Xiong, Junjie},
  booktitle={Proceedings of the 2026 CHI Conference on Human Factors in Computing Systems},
  pages={1--26},
  year={2026}
}

@article{gross2010alcoholics,
  author  = {Gross, Michael},
  title   = {Alcoholics Anonymous: Still Sober After 75 Years},
  journal = {American Journal of Public Health},
  year    = {2010},
  volume  = {100},
  number  = {12},
  pages   = {2361--2363},
  doi     = {10.2105/AJPH.2010.199349}
}

@article{joulin2016fasttext,
  title={FastText.zip: Compressing text classification models},
  author={Joulin, Armand and Grave, Edouard and Bojanowski, Piotr and Douze, Matthijs and Herv{\'e} J{\'e}gou and Mikolov, Tomas},
  journal={arXiv preprint arXiv:1612.03651},
  year={2016}
}

@article{song2020mpnet,
  title={MPNet: Masked and permuted pre-training for language understanding},
  author={Song, Kaitao and Tan, Xu and Qin, Tao and Lu, Jianfeng and Liu, Tie-Yan},
  journal={Advances in neural information processing systems},
  volume={33},
  pages={16857--16867},
  year={2020}
}

@inproceedings{phadke2026reinforcing,
  title={Reinforcing the Unreal: Subliminals and the Normalization of Unscientific Body Transformations on Reddit},
  author={Phadke, Shruti},
  booktitle={Proceedings of the 2026 CHI Conference on Human Factors in Computing Systems},
  pages={1--19},
  year={2026}
}

@inproceedings{gauthier2022will,
  title={“I will not drink with you today”: a topic-guided thematic analysis of addiction recovery on Reddit},
  author={Gauthier, Robert P and Costello, Mary Jean and Wallace, James R},
  booktitle={Proceedings of the 2022 CHI conference on human factors in computing systems},
  pages={1--17},
  year={2022}
}

@inproceedings{liu2026tracing,
  title={Tracing Everyday AI Literacy Discussions at Scale: How Online Creative Communities Make Sense of Generative AI},
  author={Liu, Haidan and Bhatia, Poorvi and Vincent, Nicholas and K Chilana, Parmit},
  booktitle={Proceedings of the 2026 CHI Conference on Human Factors in Computing Systems},
  pages={1--28},
  year={2026}
}

@inproceedings{gamage2022deepfakes,
  title={Are deepfakes concerning? Analyzing conversations of deepfakes on Reddit and exploring societal implications},
  author={Gamage, Dilrukshi and Ghasiya, Piyush and Bonagiri, Vamshi and Whiting, Mark E and Sasahara, Kazutoshi},
  booktitle={Proceedings of the 2022 CHI conference on human factors in computing systems},
  pages={1--19},
  year={2022}
}

@inproceedings{chakraborti2024we,
  title={Do We Run How We Say We Run? Formalization and Practice of Governance in OSS Communities},
  author={Chakraborti, Mahasweta and Atkisson, Curtis and St{\u{a}}nciulescu, {\c{S}}tefan and Filkov, Vladimir and Frey, Seth},
  booktitle={Proceedings of the 2024 CHI conference on human factors in computing systems},
  pages={1--26},
  year={2024}
}

@article{grootendorst2022bertopic,
  title={BERTopic: Neural topic modeling with a class-based TF-IDF procedure},
  author={Grootendorst, Maarten},
  journal={arXiv preprint arXiv:2203.05794},
  year={2022}
}

@inproceedings{andalibi2016understanding,
  title={Understanding social media disclosures of sexual abuse through the lenses of support seeking and anonymity},
  author={Andalibi, Nazanin and Haimson, Oliver L and De Choudhury, Munmun and Forte, Andrea},
  booktitle={Proceedings of the 2016 CHI conference on human factors in computing systems},
  pages={3906--3918},
  year={2016}
}

@article{stewart2025community,
  title={Community Notes: Crowd Participation and Dependence on Professional Fact-Checking Across Languages},
  author={Stewart, Elizabeth and Greenwold, Suryash and Marselo, Timotius},
  journal={arXiv preprint arXiv:2512.19947},
  year={2025}
}

@article{mohammadi2025birdwatch,
  title={From Birdwatch to Community Notes, from Twitter to X: four years of community-based content moderation},
  author={Mohammadi, Saeedeh and Chinichian, Narges and Doyal, Hannah and Bertani, Anna and Skutilova, Kristina and Cui, Hao and d'Errico, Michele and Grayson, Siobhan and Yasseri, Taha},
  journal={arXiv preprint arXiv:2510.09585},
  year={2025}
}

@inproceedings{liu2024understanding,
  title={Understanding public perceptions of AI conversational agents: A cross-cultural analysis},
  author={Liu, Zihan and Li, Han and Chen, Anfan and Zhang, Renwen and Lee, Yi-Chieh},
  booktitle={Proceedings of the 2024 CHI conference on human factors in computing systems},
  pages={1--17},
  year={2024}
}

@book{chamberlin1978our,
  title={On our own: Patient-controlled alternatives to the mental health system.},
  author={Chamberlin, Judi},
  year={1978},
  publisher={McGraw-Hill}
}

@misc{longpre2026aiobservatory,
  title = {The {AI} Observatory: A Public Measure of Real-World {AI} Use},
  author = {Shayne Longpre and
            Anka Reuel and
            Dayeon Ki and
            Cathy Mengying Fang and
            Megan Richards and
            Zhiping Zhang and
            Chuanyang Jin and
            Jenn Mickel and
            Cedric Deslandes Whitney and
            Ahmet {\"U}st{\"u}n and
            Niloofar Mireshghallah and
            Victor Ojewale and
            Ariel Lee and
            Alex (Sandy) Pentland and
            Tianshi Li and
            Yuntian Deng and
            Mykel Kochenderfer and
            Sara Hooker and
            Sanmi Koyejo},
  year = {2026},
  month = aug,
  howpublished = {Preprint},
  url = {https://www.dataprovenance.org/ai_observatory.pdf}
}

@online{anthropic2025affective,
  author = {Miles McCain and Ryn Linthicum and Chloe Lubinski and Alex Tamkin and Saffron Huang and Michael Stern and Kunal Handa and Esin Durmus and Tyler Neylon and Stuart Ritchie and Kamya Jagadish and Paruul Maheshwary and Sarah Heck and Alexandra Sanderford and Deep Ganguli},
  title = {How People Use Claude for Support, Advice, and Companionship},
  date = {2025-06-26},
  year = {2025},
  url = {https://www.anthropic.com/news/how-people-use-claude-for-support-advice-and-companionship},
}

\end{document}